%% file: cobra_arxiv.tex
\pdfoutput=1
\documentclass[11pt]{article}
\usepackage[margin=1in]{geometry}
\usepackage[T1]{fontenc}
\usepackage{amsmath,amsthm}
\usepackage{newtxtext,newtxmath}
\usepackage{graphicx,booktabs,url}
\usepackage[round]{natbib}
\usepackage{algorithm}
\usepackage[noend]{algpseudocode}

\newtheorem{theorem}{Theorem}
\newtheorem{lemma}{Lemma}
\newtheorem{lemmaS}{Lemma}
\newtheorem{corollaryS}{Corollary}
\newtheorem{propositionS}{Proposition}
\theoremstyle{definition}
\newtheorem{definition}{Definition}
\providecommand{\doi}[1]{doi: \url{#1}}
\newcommand{\comp}{\mathrm{comp}}
\newcommand{\lb}{\mathrm{lb}}
\newcommand{\ub}{\mathrm{ub}}
\newcommand{\qfm}{\texttt{quitefastmst}}
\input{numbers.tex}


\input{numbers_exact.tex}

\input{numbers_main.tex}
\input{numbers_other.tex}
\input{numbers_phases.tex}
\input{numbers_ablation.tex}

\input{numbers_parts.tex}

\title{COBRA: Certificate-Oriented Bor\r{u}vka Algorithm for Exact Euclidean Minimum Spanning Trees from Nearest-Neighbor Lists}
\author{Allan V. C. Quadros\thanks{Department of Management, Coggin College of Business, University of North Florida, Jacksonville, FL 32224, \texttt{allan.quadros@unf.edu}}
\and
Andr\'e L. F. Can\c{c}ado\thanks{Department of Statistics, University of Bras\'ilia, Bras\'ilia, DF 70910-900, Brazil, \texttt{acancado@unb.br}}}
\date{}

\begin{document}
\maketitle

\begin{abstract}
The Euclidean minimum spanning tree of a set of points is the spanning tree of smallest total edge length. Exact codes that build it with Bor\r{u}vka's algorithm search a spatial index in every round, to find for each point its nearest point in another component. Components only merge, so a lower bound on this distance that one round establishes remains valid in the later ones. We propose COBRA, an exact algorithm that uses this fact to replace most searches by conditions that we call certificates. A list of the nearest neighbors of each point, computed once and read in place of a search, gives the nearest point of another component while it contains one. Afterwards its last entry gives a distance within which the point has none, and a later search increases this distance also when it finds nothing. The point is skipped while its component has already found an edge to another component that is not longer. The same reasoning serves a whole node of the index, of any size, with one comparison or one search. We prove it exact, also when distances are tied. We implement it in parallel on a hierarchical grid and on a kd-tree, and on the grid we prove a near-linear bound on its cost, with high probability, under a density model. On sixteen data sets of 100,000 to one million points, with 1 to 20 threads on one computer, COBRA was faster than every other exact code tested, on every set and with every number of threads. The fastest other code took \numBestMin{} to \numBestLowMax{} times as long in two and three dimensions and \numBestTenMin{} to \numBestTenMax{} times as long in ten. With the certificates, at least \numNoSearchMin{} percent of the points of every set never started a search.
\end{abstract}


\section{Introduction}\label{sec:intro}
A spanning tree of $n$ points is a set of $n-1$ edges that connects all of them. The Euclidean minimum spanning tree is the spanning tree whose edges have the smallest total length. Among its applications are single-linkage clustering, network placement and the analysis of astronomical surveys \citep{march2010,wang2021pargeo}. A set of one million points has about $5\times10^{11}$ pairs, so an exact algorithm is useful at this size only if it computes a small fraction of the distances.

In the plane, \citet{shamos1975} show that the tree is contained in the dual of the Voronoi diagram. In higher dimensions, the methods in use search a spatial index. An index such as a kd-tree groups nearby points into nodes, and a search discards a whole node when a bound on its distance shows that it cannot contain the edge sought. Most of these methods organize the searches with the algorithm of \citet{boruvka1926}, which keeps a set of components. At the start every point is a component by itself. In a round, every component finds the shortest edge that joins it to another component, these edges are added, and the components that they join merge. The work of a round is to find, for the points of each component, the nearest point of another component.

We compare COBRA with three exact codes that represent the state of the art. \citet{march2010} run Bor\r{u}vka's algorithm with one traversal of pairs of nodes of a kd-tree in each round, and their method is the one in the mlpack library \citep{curtin2013mlpack}. \citet{wang2021pargeo} apply the algorithm of \citet{kruskal1956} to edges drawn from a well-separated pair decomposition, in the ParGeo library \citep{wang2022pargeo}. The most recent code is \qfm{} \citep{gagolewski2026qfm}, a package for R and Python that runs Bor\r{u}vka's algorithm over a kd-tree, in three variants.

The bottleneck that remains is the repetition of the searches. Every round asks again, for every point, which point of another component is nearest. Yet components only merge, so the points outside the component of a given point can only become fewer, and a lower bound on their distances, once established, remains true.

Three ideas remove most of this work. First, the answer is read in place of a search. A short list of the nearest neighbors of each point, computed once, gives it while the list contains a point of another component, because the first such point in the list is a nearest one. Second, when the list no longer contains such a point, its last entry gives a distance within which the point has none, and a later search from the point increases this distance also when it finds nothing. The point is skipped while its component has already found an edge to another component that is not longer than this distance. Third, the same reasoning applies to a whole node of the index, of any size, whose points belong to one component, so that one comparison or one search serves all of them. What the search establishes is kept for the later rounds.

We call a condition of this kind a certificate, and the algorithm built on them COBRA (Certificate-Oriented Bor\r{u}vka Algorithm). We prove that COBRA is exact, also when several pairs of points are at the same distance, a case that \citet{boruvka1926} and \citet{march2010} exclude by assumption and that is frequent in data on a regular grid.

We implement COBRA on a hierarchical grid for two and three dimensions, where we bound its cost by $O(n\log^2 n)$ operations, with high probability, under a density model, and on a kd-tree for higher dimensions. We tested it on sixteen data sets of 100,000 to one million points, with 1 to 20 threads on one computer, together with the three codes above and a code based on the Delaunay triangulation. It passed tests of exactness on the sixteen sets, and it was faster than every other code in each of the 96 combinations of a data set and a number of threads. The fastest other code took \numBestMin{} to \numBestLowMax{} times as long in two and three dimensions and \numBestTenMin{} to \numBestTenMax{} times as long in ten.

The first idea is simple, and its measured effect is large. Joining every point to the first point of its list added \numNNMin{} to \numNNMax{} percent of the edges of the tree without a search. In the next round the list gave a nearest point of another component for at least \numListFirstMin{} percent of the points. With the three ideas, at least \numNoSearchMin{} percent of the points of every set never started a search. With one thread, the rounds of \qfm{} after its first took \numQfmLaterLowMin{} to \numQfmLaterLowMax{} times as long as the corresponding rounds of COBRA in two and three dimensions. In ten, where both codes use a kd-tree, they took \numQfmLaterTenMin{} to \numQfmLaterTenMax{} times as long. The grid keeps the lists and the remaining searches local in two and three dimensions, and the code builds the lists with hand-written instructions that process several points at a time (Section~\ref{sec:time}).

The online supplement contains the proofs that the paper omits, and the documentation of the replication package describes the programs, the data sets and the protocol of the study. We cite their sections and results with the letters S and D.

\section{Background and Existing Exact Algorithms}\label{sec:prelim}

\subsection{Bor\r{u}vka's Algorithm and Spatial Indexes}\label{sec:boruvka}

Let $V=\{1,\dots,n\}$ be a set of $n\ge 2$ points of $\mathbb{R}^D$, and let $d(i,j)$ be the Euclidean distance between the points $i$ and $j$. An edge is a pair of points, its weight is their distance, and an edge is lighter than another if its weight is smaller. The algorithm of \citet{boruvka1926} maintains a forest $F$ on $V$, a set of edges without a cycle, initially empty. A \emph{component} is a connected component of $F$, and an edge \emph{leaves} a component $C$ if exactly one of its endpoints belongs to $C$. In each round, every component selects a lightest edge leaving it, and the selected edges are added to $F$. Such an edge always belongs to a minimum spanning tree \citep{march2010}, and when no two distances are equal every round at least halves the number of components, so at most $\lceil\log_2 n\rceil$ rounds are needed. With equal distances the selected edges may close a cycle. We then let each component add at most one edge in a round, and never an edge that would close a cycle, which still gives a minimum spanning tree (Section~S1).

\label{sec:index}The lightest edge leaving a component joins one of its points to the nearest point outside it, which a spatial index finds without examining all points. An index is here a rooted tree of \emph{nodes}, each with a nonempty set of points. The root contains all points, and the children of a node partition its points. A node without children is a \emph{leaf}, the \emph{level} of a node is the largest number of steps from the node down to a leaf, and $i\in\nu$ means that the node $\nu$ contains the point $i$. For a point $i$ and nodes $\nu$ and $\mu$, the index computes a lower bound $\lb(i,\nu)$, an upper bound $\ub(i,\nu)$ and a lower bound $\lb(\nu,\mu)$ that satisfy
\begin{equation}\label{eq:bounds}
\lb(i,\nu)\le\min_{p\in\nu}d(i,p),\qquad \ub(i,\nu)\ge\max_{p\in\nu}d(i,p),\qquad
\lb(\nu,\mu)\le\min_{p\in\nu,\,q\in\mu}d(p,q).
\end{equation}
In a kd-tree or a grid, each node has a box that contains its points, and the bounds are the smallest and largest distances from $i$ to the box of $\nu$ and the smallest distance between two boxes.

\subsection{Existing Exact Algorithms}\label{sec:codes}

Exact algorithms in use follow three routes. The first computes the Delaunay triangulation, which contains the tree \citep{shamos1975}, in $O(n\log n)$ time in the plane, a bound that \citet{march2010} note worsens to $O(n^2\log n)$ in three or more dimensions. The second, that of ParGeo, draws its edges from a well-separated pair decomposition, and \citet{wang2021pargeo} prove that their parallel algorithm performs $O(n^2)$ operations in total. The third, to which COBRA belongs, runs Bor\r{u}vka's algorithm over a spatial index.

On the third route, \citet{march2010} bound the time of their algorithm by $O(n\log n\,\alpha(n))$ times a factor that depends on the data, where $\alpha$ is related to the inverse of Ackermann's function. The bound holds on a cover tree, and \citet{elkin2022} report a gap in its proof. The package \qfm{} \citep{gagolewski2026qfm} searches the index from each point in its first variant, and its other two variants treat whole leaves and pairs of nodes. Its manual states no bound.

The two codes differ also in what they keep from one round to the next. \citet{march2010} reset the edges found for the components at the start of every round. They record whether all points of a node belong to one component, call such a node fully connected, and omit a pair of nodes whose points all belong to the same component. In its first two variants, \qfm{} keeps, for each point, the point of another component found by its last search, which it calls an alien, and the distance to it. It uses this point again, without a search, while the point remains in another component. It omits the next search while the component has already found an edge leaving it that is not heavier, and it records every edge that it finds for the components of both endpoints. The mutual reachability distance of \citet{campello2013hdbscan} is the largest of the distance between two points and their two core distances, where the core distance of a point is the distance to its neighbor of a fixed rank. Under that distance \qfm{} reads the list that defines the core distance. For the Euclidean distance, neither code keeps a list of more than one neighbor, and neither keeps a bound or an edge for the nodes above the leaves. Components only merge, so more can be kept between rounds.

\section{The COBRA Algorithm}\label{sec:cert}
COBRA keeps from one round to the next a list of neighbors for every point, which it reads in place of a search. For every point whose neighbors in the list have all joined its component it keeps a radius, and the smallest of these radii serves a whole node of the index, of any size.

\subsection{Overview of a Round}\label{sec:overview}

We write $\comp(i)$ for the component of the current forest $F$ that contains the point $i$. A point $p$ is an \emph{alien} of $i$ if $\comp(p)\ne\comp(i)$. The lightest edge leaving a component joins one of its points to a nearest alien of that point. A round must therefore establish, for each point, either a nearest alien or the fact that the edge to it is not lighter than a known edge leaving the component. A \emph{certificate} is a condition that establishes one of the two without a search from the point.

A point \emph{offers} an edge to its component $C$ when it proposes the edge as the lightest edge leaving $C$. An edge that leaves $C$ also leaves the component of its other endpoint, so COBRA offers every edge to both components. We call this the bidirectional update. The \emph{candidate} $B_C$ is the smallest weight among the edges leaving $C$ that have been offered to $C$ so far in the round, and $B_C=+\infty$ before the first offer.

Before the first round, COBRA computes the $K$ nearest neighbors of every point, for a small fixed $K$, and stores them as a list in order of distance. It then joins every point to the first point of its list, unless the edge would close a cycle. We call this step the nearest-neighbor round. It needs no search.

\begin{figure}[t]
\centering
\includegraphics[width=\textwidth]{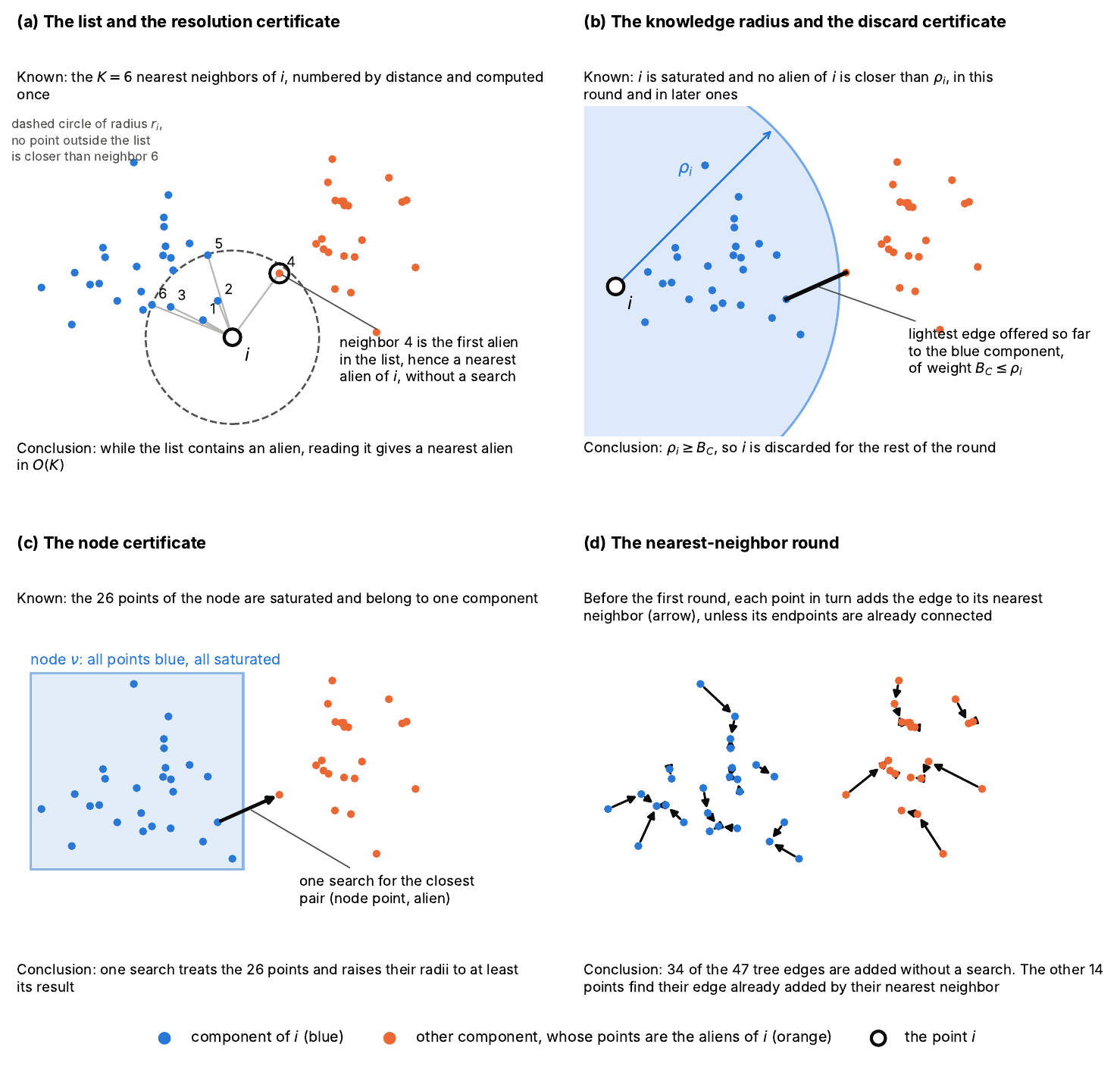}
\caption{The three certificates of Section~\ref{sec:cert} and the nearest-neighbor round on one example. Blue and orange points are the two components of panels (a) to (c), and the aliens of a blue point are the orange points. Each panel states above the picture what is known and below it what follows. (a) The list, whose first alien is a nearest alien of $i$, so that $i$ needs no search (Lemma~\ref{lem:res}). (b) The knowledge radius, with $\rho_i\ge B_C$, so that $i$ is discarded (Lemma~\ref{lem:disc}). (c) The node certificate, with one search for a node of saturated points of one component (Lemma~\ref{lem:node}). (d) The nearest-neighbor round that precedes the first round.}
\label{fig:certs}
\end{figure}

Each later round has three phases. In phase A, every point whose list contains an alien offers the edge to the first alien in the list. In phase B, each remaining point is discarded, offers again an edge found by an earlier search, or starts a search of the index under a bound, and a search that finds nothing may be repeated under a larger bound. A node whose points all belong to one component and have no alien in their lists receives the same treatment as a whole. In phase C, each component in turn adds the edge of its candidate, unless that edge would close a cycle. Figure~\ref{fig:certs} shows an example.

The certificates rest on two properties of a round. The first is that components only merge, so a point never gains an alien, and a lower bound on the distance from a point to its aliens holds in all later rounds. The second is that, within a round, the candidate $B_C$ never increases. If no alien of a point of $C$ is closer than $B_C$ at some moment of a round, then none is closer than $B_C$ at any later moment of that round.

\subsection{Neighbor Lists and the Resolution Certificate}\label{sec:list}

Let $L_i=(j_1,\dots,j_K)$ be the list of the point $i$, in nondecreasing order
of distance, with $1\le K\le n-1$ and ties broken arbitrarily. Let $r_i=d(i,j_K)$ be the distance from $i$ to
the last point of its list. The list is \emph{complete}, in the sense that every point other than $i$ that is not in $L_i$ is at distance at least $r_i$ from $i$. A point of $L_i$ is an alien of $i$ while it belongs to another component, and it ceases to be one when its component merges with that of $i$.

\begin{lemma}[resolution]\label{lem:res}
If $L_i$ contains an alien of $i$, then the first alien in $L_i$ is a nearest alien of $i$.
\end{lemma}
\begin{proof}
Let $j_m$ be the first alien in $L_i$. Every other alien in $L_i$ follows $j_m$ in the list and is therefore at
distance at least $d(i,j_m)$ from $i$. Every alien outside $L_i$ is at distance at least $r_i$, because the list is
complete, and $r_i\ge d(i,j_m)$, because the list is ordered.
\end{proof}

A point whose list contains an alien thus reads a nearest alien from its list and needs no search (Figure~\ref{fig:certs}a). A point never gains an alien, so a list in which no alien is found contains none in any later round, and it is not read again.

\subsection{The Knowledge Radius and the Discard Certificate}\label{sec:radius}

When all $K$ neighbors of a point have joined its component, its list contains no alien. We call such a point \emph{saturated}, and it remains saturated in all later rounds. The list still bounds the distance to the aliens, which now all lie outside it. No alien of a saturated point $i$ is closer to it than $r_i$, because its list is complete and contains no alien.

\begin{definition}\label{def:rho}
A number $\rho_i\ge 0$ is a \emph{knowledge radius} of the point $i$ if no alien of $i$ is closer to $i$ than
$\rho_i$.
\end{definition}

By the first property of Section~\ref{sec:overview}, a knowledge radius of $i$ in one round is a knowledge radius of $i$ in every later round. COBRA stores one radius for each saturated point and never lowers it. When $i$ becomes saturated, $\rho_i$ is set to $r_i$, which is read from its list.

\begin{lemma}[discard]\label{lem:disc}
Let $i$ be a saturated point of a component $C$. If $\rho_i\ge B_C$ at some moment of a round, then from that moment
until the end of the round no edge from $i$ to an alien of $i$ is lighter than $B_C$.
\end{lemma}
\begin{proof}
Every alien of $i$ is at distance at least $\rho_i\ge B_C$ from $i$ at that moment. By the second property of Section~\ref{sec:overview}, none is closer than $B_C$ at any later moment of the round.
\end{proof}

A saturated point with $\rho_i\ge B_C$ is therefore discarded for the rest of the round, without a search (Figure~\ref{fig:certs}b).

\subsection{The Search from a Point}\label{sec:search}

Before it searches from a saturated point $i$ of a component $C$ that is not discarded, COBRA tests whether the alien found by the last search from $i$ is still an alien of $i$.

\begin{lemma}[reuse]\label{lem:reuse}
Suppose that an earlier search found a nearest alien $j$ of the point $i$. If $j$ is still an alien of
$i$, then $j$ is a nearest alien of $i$.
\end{lemma}
\begin{proof}
By the first property of Section~\ref{sec:overview}, every alien of $i$ in the current round was an alien of $i$ when $j$
was found, and is therefore not closer to $i$ than $j$.
\end{proof}

In that case $i$ offers the edge $(i,j)$ again, as the result of that earlier search.

Otherwise COBRA searches from $i$. The search takes a \emph{search bound} $b$, by default $B_C$ itself, and looks for a nearest alien of $i$ at distance less than $b$. We call a node \emph{uniform in $C$} if all its points belong to $C$. The search reads the points of every leaf of the index, except that it omits a node $\mu$ in three cases. The first is that $\mu$ is uniform in $C$. The second is that $\lb(i,\mu)$ is at least the smallest distance found so
far, or at least $b$ if no alien has been found. The third is that $\ub(i,\mu)<\rho_i$, because then every point of
$\mu$ is closer to $i$ than $\rho_i$ and none is an alien of $i$.

\begin{lemma}[bounded search]\label{lem:bounded}
Let $i$ be a saturated point with $\rho_i<b$. A search from $i$ under the search bound $b$ either finds a nearest alien of $i$, at a distance $s<b$, or establishes that no alien of $i$ is closer than $b$. In the first case $s$ is a knowledge radius of $i$, in the second case $b$ is one, and neither is smaller than $\rho_i$.
\end{lemma}
\begin{proof}
A node omitted in the first or in the third case contains no alien of $i$. A node omitted in the second case contains no alien closer than the smallest distance found so far, or closer than $b$ if no alien has been found. Every point lies in a leaf, and the search reads the points of every leaf that is neither omitted nor contained in an omitted node. An alien that the search does not read is therefore not closer than the alien that it returns, or not closer than $b$ if it returns none. The search thus returns a nearest alien of $i$ if an alien lies at distance less than $b$, and it returns none only if no alien lies there. In the first case $s\ge\rho_i$ by Definition~\ref{def:rho}, and in the second $b>\rho_i$ by hypothesis.
\end{proof}

The lemma holds for every search bound, so $b$ changes the cost of a search and not its correctness. In the first case $i$ offers the edge to the alien found and COBRA sets $\rho_i$ to $s$, and in the second it sets $\rho_i$ to $b$, so the radius never decreases.

Unlike the distance that \qfm{} keeps for a point, the radius starts at the distance to the $K$th neighbor, and it rises also when a search finds no alien.

\subsection{The Node Certificate}\label{sec:node}

When all points of a node belong to one component $C$, they have the same aliens, the points outside $C$, and when they are also saturated, one comparison or one search can serve all of them. For such a node $\nu$, let $\rho_\nu=\min_{i\in\nu}\rho_i$.

\begin{lemma}[node]\label{lem:node}
Let $\nu$ be a node that is uniform in $C$ and whose points are all saturated. Suppose that some point lies outside $C$, and let $s$ be the smallest distance between a point of $\nu$ and a point outside $C$.
\begin{enumerate}
\item[(i)] If $\rho_\nu\ge B_C$ at some moment of a round, then from that moment until the end of the round no edge
from a point of $\nu$ to a point outside $C$ is lighter than $B_C$.
\item[(ii)] The number $s$ is a knowledge radius of every point of $\nu$.
\end{enumerate}
\end{lemma}
\begin{proof}
Part (i) is Lemma~\ref{lem:disc} applied to each point of $\nu$, because $\rho_i\ge\rho_\nu$ for every $i\in\nu$.
For part (ii), no point outside $C$ is closer than $s$ to any point of $\nu$, by the definition of $s$.
\end{proof}

By part (i), a node with $\rho_\nu\ge B_C$ is discarded with one comparison. A node that is not discarded offers again the pair $(i,p)$ kept from its last search while $p$ remains outside $C$, by the argument of Lemma~\ref{lem:reuse}. Failing that, and if $\rho_\nu<b$ for the search bound $b$, one search looks for a pair $(i,p)$ of smallest distance less than $b$, with $i\in\nu$ and $p$ outside $C$ (Figure~\ref{fig:certs}c). The search omits a node $\mu$ that is uniform in $C$, or whose lower bound $\lb(\nu,\mu)$ is at least the smallest distance found so far, or at least $b$ if no pair has been found. Inside $\nu$ it omits every point whose radius is at least that value, because no alien of such a point is closer. A pair that the search finds is therefore a closest pair between $\nu$ and the points outside $C$.

If the search finds a pair, its distance is $s$, and the edge $(i,p)$ is offered as after a search from a point. By part (ii), the radius of every point of $\nu$ is then raised to $s$ if it is smaller. If the search finds no pair, then $s\ge b$, so $b$ is a knowledge radius of every point of $\nu$, and the radii are raised to $b$ in the same way.

After a dense group of points has become one component, a few searches from large nodes thus replace one search from each leaf. Unlike mlpack and \qfm{}, COBRA keeps for the later rounds what the search from a uniform node above the leaves establishes.

\subsection{Components without a Candidate}\label{sec:closed}

Phase A can leave a component $C$ without a candidate. All its points are then saturated, because a point that is not saturated offers an edge. We call the component \emph{closed}, and it keeps this name until the end of the round, also after it receives a candidate. Its first search would have an infinite search bound. From the interior of a large closed component it would read the index out to the border of the component, whereas a search that starts near the border finds a short edge after a few nodes.

COBRA therefore searches a closed component under a search bound that starts small and doubles. Phase B treats the saturated points and nodes in one or more \emph{passes}, numbered $k=0,1,\dots$, and pass $k$ has a \emph{cap} $t_k$, where $t_0>0$ is a constant of the index and $t_{k+1}=2t_k$. In pass $k$ the search bound of a closed component $C$ is $b=\min(B_C,t_k)$, and in every other component it is the value of $B_C$ when the search starts. A point or node of $C$ whose radius is at least $t_k$ and smaller than $B_C$, and that has no kept alien or pair to offer, is \emph{deferred}, that is, neither discarded nor searched in the pass.

After pass $k$, a closed component $C$ is \emph{pending} if $B_C>t_k$. Pass $k+1$ treats again the saturated points and the nodes of the pending components, and phase B ends after the first pass that leaves no component pending.

\subsection{Correctness of a Round}\label{sec:round}

The certificates leave some points without a search and some without an offer, and the round is nevertheless correct.

\begin{theorem}[correctness of a round]\label{thm:round}
Suppose that the forest has more than one component and that, in a round, every point whose list contains an alien
has offered the edge to the first alien in its list. Suppose also that, when phase B ends, every saturated point $i$ of every component $C$ has offered an edge to a nearest alien or has $\rho_i\ge B_C$. Then, when phase B ends, $B_C$ is the
weight of the lightest edge leaving $C$, for every component $C$.
\end{theorem}
\begin{proof}
Let $m_C$ be the weight of the lightest edge leaving $C$, and for $i\in C$ let $s_i$ be the distance from $i$ to its
nearest alien, so that $m_C=\min_{i\in C}s_i$. A finite candidate is the weight of an edge leaving $C$, so $B_C\ge
m_C$. A point whose list contains an alien has offered an edge of weight $s_i$ by Lemma~\ref{lem:res}, and so has a saturated point that has offered an edge to a nearest alien. For every other point, $s_i\ge\rho_i\ge B_C$ when phase B ends, because $\rho_i$ is a knowledge radius (Lemma~S2). Because $B_C$ never increases, $B_C\le\min_{i\in C}s_i=m_C$ when phase B ends.
\end{proof}

COBRA satisfies the hypothesis on the saturated points. Every treatment of a saturated point, alone or in its node, leaves it with an edge offered to a nearest alien or with a radius of at least $B_C$. Both properties persist, because $B_C$ never increases and no radius decreases. The exception is a pass $k$ of a closed component, in which the radius may reach only the cap $t_k$. The passes continue while $B_C>t_k$ for some closed component, so the last pass that treats a component leaves $B_C\le t_k\le\rho_i$ for each point that it defers or raises to the cap. Phase B ends, because the caps double and a closed component is not pending after a pass that treats it under a cap above the weight of the lightest edge leaving it (Proposition~S1).

\subsection{The Algorithm, Its Exactness and Its Parallel Execution}\label{sec:alg}

Algorithm~\ref{alg:cobra} states COBRA for a generic index. Line 5 marks the nodes that are uniform and their components, in time linear in the number of points and nodes. The procedure \textsc{Treat} descends from the root, treats as a whole every uniform node whose points are all saturated, and treats one at a time the saturated points of the other leaves.

\begin{algorithm}[tp]\linespread{1.0}\selectfont\footnotesize
\caption{COBRA}\label{alg:cobra}
\begin{algorithmic}[1]
\Require points $V$ in $\mathbb{R}^D$, list length $K$, an index with the bounds of~\eqref{eq:bounds} and a cap $t_0>0$
\Ensure the edges of a minimum spanning tree of $V$
\State build the index; for every point $i$ compute the list $L_i$ and $r_i$
\State $F\leftarrow\emptyset$
\State for $i=1,\dots,n$ in turn, add the edge from $i$ to $j_1$ to $F$ unless it would close a cycle \Comment{nearest-neighbor round}
\While{$F$ has more than one component}
  \State compute the component of every point and of every uniform node
  \State $B_C\leftarrow+\infty$ for every component $C$
  \ForAll{points $i$ that are not saturated} \Comment{phase A}
     \State read $L_i$ from its first point until an alien $j$ is found
     \State if $j$ exists, offer $(i,j)$; otherwise mark $i$ as saturated and set $\rho_i\leftarrow r_i$ \Comment{Lemma~\ref{lem:res}}
  \EndFor
  \State compute $\rho_\nu$ for every node $\nu$ whose points are all saturated
  \State mark as closed every component $C$ with $B_C=+\infty$
  \State $k\leftarrow0$; \Call{Treat}{root of the index, $t_0$} \Comment{phase B, pass 0}
  \While{some closed component $C$ has $B_C>t_k$} \Comment{$C$ is pending}
     \State $k\leftarrow k+1$; $t_k\leftarrow 2t_{k-1}$; \Call{Treat}{root of the index, $t_k$} for the points and nodes of the pending components
  \EndWhile
  \ForAll{components $C$, in turn} \Comment{phase C}
     \State add an edge of weight $B_C$ offered to $C$ to $F$ unless it would close a cycle \Comment{Theorem~\ref{thm:round}}
  \EndFor
\EndWhile
\State \Return $F$
\Statex
\Procedure{Treat}{node $\nu$, cap $t$}
  \If{$\nu$ is uniform in a component $C$ and all its points are saturated}
     \State $b\leftarrow\min(B_C,t)$ if $C$ is closed, and $b\leftarrow B_C$ otherwise \Comment{search bound}
     \If{$\rho_\nu\ge B_C$} discard $\nu$ \Comment{Lemma~\ref{lem:node}(i)}
     \ElsIf{the pair $(i,p)$ kept for $\nu$ has $p$ outside $C$} offer $(i,p)$ \Comment{Lemma~\ref{lem:reuse}}
     \ElsIf{$\rho_\nu<b$} search for the closest pair $(i,p)$ with $i\in\nu$, $p\notin C$ and $d(i,p)<b$
        \State if a pair is found, offer $(i,p)$, keep it for $\nu$ and raise the radii of the points of $\nu$ to its distance, and otherwise raise them to $b$ \Comment{Lemma~\ref{lem:node}(ii)}
     \EndIf
  \ElsIf{$\nu$ is a leaf}
     \ForAll{saturated points $i$ of $\nu$, with $C=\comp(i)$}
        \State $b\leftarrow\min(B_C,t)$ if $C$ is closed, and $b\leftarrow B_C$ otherwise
        \If{$\rho_i\ge B_C$} discard $i$ \Comment{Lemma~\ref{lem:disc}}
        \ElsIf{the alien $j$ kept for $i$ is still an alien of $i$} offer $(i,j)$ \Comment{Lemma~\ref{lem:reuse}}
        \ElsIf{$\rho_i<b$} search for the nearest alien $j$ of $i$ with $d(i,j)<b$
           \State if $j$ is found, offer $(i,j)$, keep $j$ for $i$ and raise $\rho_i$ to $d(i,j)$, and otherwise raise $\rho_i$ to $b$ \Comment{Lemma~\ref{lem:bounded}}
        \EndIf
     \EndFor
  \Else{} \Call{Treat}{$\mu$, $t$} for every child $\mu$ of $\nu$ that contains a saturated point
  \EndIf
\EndProcedure
\end{algorithmic}
\end{algorithm}

In exact arithmetic, Algorithm~\ref{alg:cobra} returns a minimum spanning tree, also when distances are tied. In each round the forest has more than one component. Phase A treats every point that is not saturated, and \textsc{Treat} reaches every saturated point, alone or in a node, so the hypotheses of Theorem~\ref{thm:round} hold when phase B ends, by Proposition~S1. The candidate of each component is then the weight of the lightest edge leaving it, which is finite. The nearest-neighbor round and phase C add, for each point or component in turn, one lightest edge leaving it unless that edge would close a cycle. All their edges therefore belong to one minimum spanning tree, by Corollary~S1 and Lemma~S1. If the edge of a component is not added, its endpoints are already connected by edges added earlier in the same step, and one of these edges leaves the component. Each round, including the nearest-neighbor round, therefore at least halves the number of components, and the loop ends after at most $\lceil\log_2 n\rceil$ rounds. Then $F$ is a spanning tree contained in that minimum spanning tree, hence that tree.

\label{sec:par}The components are fixed during a round, so several threads process the points of phase A, and the points and nodes of one pass of phase B, in any order. Each thread keeps its own candidate for every component, and after phase A the threads also share the smallest of these candidates, which a thread lowers with an atomic operation when it offers a lighter edge. A thread compares a radius with the smaller of its own candidate and the shared value. This value is never below $B_C$, and each point and each node is treated by one thread in a pass, so the certificates remain valid. The index, the lists, the nearest-neighbor round and phase C are also parallel. The parallel forms of the last two add the edges of one sequential order of the points or of the components, so Lemma~S1 covers them. Section~S3 gives the arguments, and Section~D6 lists the sequential steps.

\section{COBRA on a Grid and on a kd-Tree}\label{sec:inst}
Section~\ref{sec:cert} states COBRA for any index with the bounds of~\eqref{eq:bounds}. In two and three dimensions we use a grid, on which neighbors and nearest aliens are found by reading the cells around a cell in order of distance. In higher dimensions we use a kd-tree.

\subsection{A Hierarchical Grid for Two and Three Dimensions}\label{sec:grid}

The grid covers the bounding box of the points with cubic cells of side $h$, the \emph{fine cells}, and a cell that contains points is \emph{occupied}. A rule that Section~S4 states chooses the side so that an occupied fine cell contains about eight points on average. We call this average the \emph{occupancy}, and eight is its default. The fine cells form level 0, and a cell of level $m\ge1$ has side $H_m=2^mh$ and is the union of $2^D$ cells of level $m-1$, up to a level with a single cell. The cells above level 0 are the \emph{coarse cells}. They give the node certificate larger nodes, and they carry a search across empty space. The grid is thus an index in the sense of Section~\ref{sec:boruvka}, whose nodes are the occupied cells of all levels and whose leaves are the occupied fine cells, and the box of a node is its cell. Each cell has integer coordinates, which count the cells of its level from the lower corner of the bounding box.

A \emph{ring} $r$ of a cell consists of the cells of the same level whose integer coordinates differ from its own by at most $r$, and by exactly $r$ in at least one coordinate. At least $r-1$ whole cells lie between a cell and its ring $r\ge1$, so a point of a cell of level $m$ is at distance at least $(r-1)H_m$ from every point of that ring.

A search starts at the fine cell of the point, or at the cell that is the node, and reads the rings 0 to $R_0$ of that cell, with $R_0=2$ by default. Within a ring it applies the rules of Sections~\ref{sec:search} and~\ref{sec:node} to each cell and descends into the cells that it cannot omit. Let $m$ be the level of the cell. No point of ring $r\ge1$ or beyond is closer than $(r-1)H_m$, so the search stops before ring $r$ once this value reaches the smallest distance found, or the search bound $b$ if nothing has been found. On the grid the first cap of Section~\ref{sec:closed} is $t_0=h$.

On one level the number of rings that a search reads grows with the width, in cells, of the empty space around a cluster. COBRA therefore lets the search \emph{climb}. After the rings 0 to $R_0$, it continues from the parent of its cell, the cell of the next level that contains it.

\begin{lemma}[coverage]\label{lem:cover}
Let $c$ be a cell of level $m$, let $c'$ be its parent, and let $R\ge0$ and $R'\ge1$ be integers. If $R'\le\lfloor (R+1)/2\rfloor$, the rings 0 to $R'-1$ of $c'$ are contained in the rings 0 to $R$ of $c$.
\end{lemma}

\begin{figure}[t]
\centering
\includegraphics[width=0.95\textwidth]{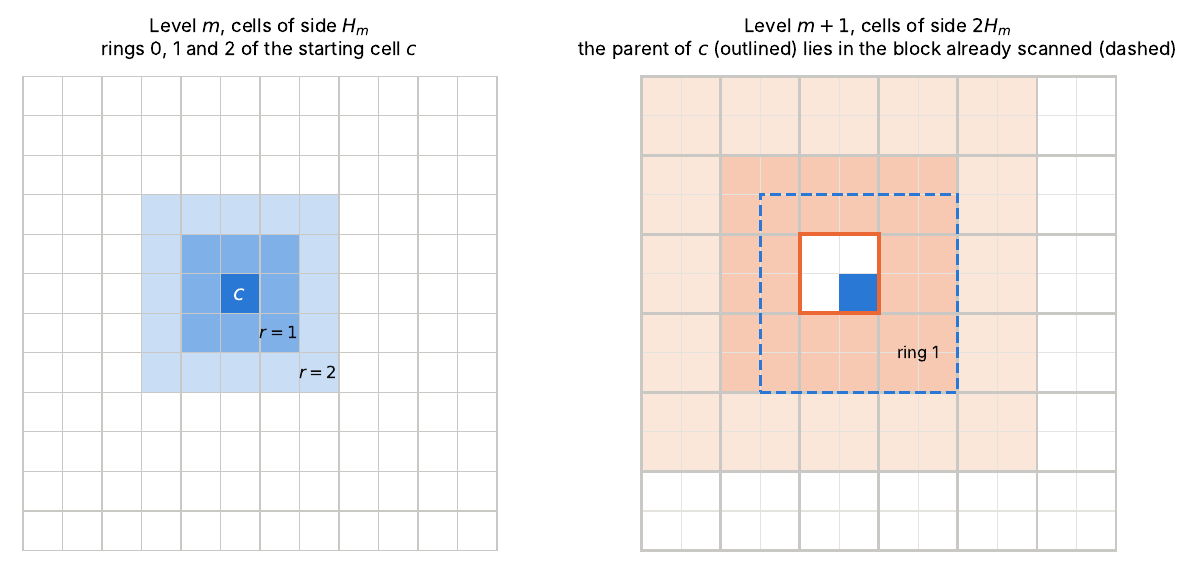}
\caption{A search on the grid that climbs one level. The left panel shows rings 0, 1 and 2 around the cell $c$ at level $m$, where no point of ring $r$ is closer than $(r-1)H_m$. The right panel shows the parent of $c$, which by Lemma~\ref{lem:cover} lies inside the block already scanned, so that the search continues with ring 1 of the parent, whose cells are twice as large.}
\label{fig:escalation}
\end{figure}

By the lemma, a search that has read the rings 0 to $R\ge1$ of a cell continues with ring $R'=\lfloor (R+1)/2\rfloor\ge1$ of the parent and reads $R_0$ rings from that one on (Figure~\ref{fig:escalation}). The origin of the search lies also in the parent, so the bound of the rings remains valid, and each climb doubles the side of the cells, so an empty region $g$ cells wide is crossed in $O(\log g)$ rings. Section~S2 proves the lemma and states the whole search as an algorithm.

A search from a node examines pairs of cells, one inside the node and one in a ring, and under a large cap it would examine pairs that a closer pair, found later, excludes. In a pass whose cap is at least $\tau=h(\log_2 n)^{3/4}$, such a search in a closed component therefore takes the pairs from a priority queue, in order of their lower bound, and returns a closest pair as before (Section~S2).

The lists of all points of a fine cell are computed together, from the occupied cells of rings 0, 1 and 2, with $K=6$ by default. Before ring $r\ge1$ is read, every point not yet read lies beyond a face of the block of rings 0 to $r-1$. A list is therefore complete in the sense of Section~\ref{sec:list} if its $K$th distance is at most the distance from the point to the nearest such face, and the scan ends as soon as this test holds. A list that is incomplete after ring 2 continues on ring 3 and then climbs as a search does.

We bound the work of COBRA on the grid for points that fill a region. Let the points be independent with a density $f$ on a bounded convex set $\Omega\subset\mathbb{R}^D$ with nonempty interior, with $0<f_{\min}\le f\le f_{\max}$ on $\Omega$. An operation is an arithmetic operation, a comparison, a memory access or the lookup of a cell by its integer coordinates, and the bound is for Algorithm~\ref{alg:cobra} with $R_0=2$ and any constant list length, occupancy and number of threads.

\begin{theorem}[cost on the grid]\label{thm:cost}
Let $D$ be 2 or 3. Under the model above there are constants $c$ and $n_0$ such that, for $n\ge n_0$, COBRA on the grid performs at most $c\,n\log^2 n$ operations with probability at least $1-3n^{-2}$.
\end{theorem}

The proof, in Section~S4, relies on the marking of the cells of all levels in every round, on the passes and on the rule for the side of the cells. Let $\varepsilon_n$ be a constant times $(\log n/n)^{1/D}$. With the stated probability, the side $h$ is of order $n^{-1/D}$, every ball of radius $\varepsilon_n/4$ centered in $\Omega$ contains more than $K$ points, and every ball of radius $4\varepsilon_n$ that contains a point contains $O(\log n)$ points. Because $\Omega$ is convex, the lightest edge leaving any component is then shorter than $\varepsilon_n$, and no search bound exceeds $2\varepsilon_n$. A search from a point then costs $O(\log n)$ operations, and a search from a node $O(\log n)$ for each of its points. The bounds for the passes of a round sum to a constant times the bound for the last pass, and there are at most $\lceil\log_2 n\rceil$ rounds of $O(n\log n)$ operations. The model excludes groups of points separated by empty space, for which we prove no bound.

\subsection{A kd-Tree for Higher Dimensions}\label{sec:kd}

Reading cells in rings is not practical in higher dimensions, because the block of rings 0 and 1 alone has $3^D$ cells. The index is then a kd-tree, whose leaves hold at most 48 points by default, the \emph{leaf size}.

The lists on a kd-tree have two constructions, and neither is faster on all data. The \emph{single-tree construction} searches the tree from each point, and the \emph{dual-tree construction} serves all points with one traversal of pairs of nodes. COBRA times both on a sample of pairs of neighboring subtrees, one construction on each subtree of a pair, and computes the remaining lists with the one that took less time per point, a choice that we call the \emph{sampling rule}. Each construction searches the whole tree and returns a complete list in order of distance for every point that it serves. The lists of the sample are therefore kept, and every list is ordered and complete. The default is $K=4$.

A search from a point $i$ keeps a priority queue of nodes, initially the root, and the key of a node is a lower bound on the distance from $i$ to its aliens in the node. While the smallest key is less than the search bound $b$, the search removes the node with that key. It omits a node that is uniform in the component of $i$ or whose upper bound is less than $\rho_i$, replaces any other node above the leaves by its two children, and reads any other leaf. A leaf without an alien of $i$ is omitted as well, and any other leaf returns to the queue with the distance from $i$ to its nearest alien as key. If this distance is less than $b$ and no larger than every key that remains, the search returns that alien. It is a nearest alien of $i$, because every other alien lies in a node of the queue and the keys are lower bounds. If the smallest key reaches $b$, the search returns no alien, and none is closer than $b$ for the same reason. These are the two outcomes of Lemma~\ref{lem:bounded}, so its conclusions hold for this search.

The queue is kept between rounds and resumed by the next search from the point, so we call it a \emph{resumable queue}. Resuming is valid by the first property of Section~\ref{sec:overview}, because in all later rounds every key remains a lower bound and an omitted node contains no alien of $i$. A leaf is read again whenever it is removed, so an alien found in an earlier round is never returned without a new reading.

A search from a node descends pairs of nodes with the rules of Section~\ref{sec:node} and keeps no queue. The box of a node of a kd-tree can be much larger than the set of its points, so COBRA adds a lower bound computed from the points. Let $\nu$ and $\mu$ be the two nodes of a pair, and let $u$ be the vector from the centroid of $\nu$ to the centroid of $\mu$, where the centroid of a node is the mean of its points. Let $\sigma$ be the smallest inner product $\langle q,u\rangle$ over the points $q$ of $\mu$ minus the largest inner product $\langle p,u\rangle$ over the points $p$ of $\nu$. The Cauchy--Schwarz inequality gives $|q-p|\,|u|\ge\langle q-p,u\rangle\ge\sigma$, where $|\cdot|$ is the Euclidean norm. If $u$ is not zero and $\sigma>0$, every point of $\nu$ is therefore at distance at least $\sigma/|u|$ from every point of $\mu$.

When $u$ is not zero, the search omits the pair if $\sigma/|u|$ is at least the smallest distance found so far, or the search bound if no pair has been found. For two leaves, it applies the same test, with the same vector $u$, to a single point of the first leaf against the points of the second. We call the two tests the \emph{separation certificate}. Each omission covers only pairs of points at distance at least the smallest distance found at that moment, or the search bound, as the omissions of Section~\ref{sec:node} do, so the search still returns a closest pair. COBRA makes a test only while timings on a sample of the pairs predict that it saves more than it costs (Section~D6), and a test that is not made omits nothing.

On the kd-tree $t_0=+\infty$, so no component is pending and phase B has one pass. At the end of a round the code keeps, for each component, a second edge offered to it, to a component other than the one that the edge of its candidate reaches. It offers this edge again at the start of the next round if its endpoints are still in different components. Such an edge leaves the components of its two endpoints, so Theorem~\ref{thm:round} is not affected, and a component can then have a finite candidate before phase A.

\subsection{Related Techniques}\label{sec:related}

On one level of the grid, a search that reads ring after ring is the spiral search of \citet{bentley1980}. The incremental nearest neighbor algorithm of \citet{hjaltason1999} also resumes a priority queue, to obtain the next nearest object. \citet{konecny1997} state the bound of the separation certificate for two convex sets and a unit direction, and \citet{gilbert1988} start their distance algorithm from the direction between the centroids of two sets of vertices. \citet{funfzig2003} omit pairs of nodes of two bounding-volume hierarchies by such a bound along fixed directions.

\section{Computational Study}\label{sec:exp}
The replication package repeats the study of this section and regenerates every number, table and figure of the paper, together with supporting tables (Section~D12).

\subsection{Setup}\label{sec:setup}
\paragraph{Machine.} We made all measurements on one laptop computer with an Intel Core i7-12700H processor and 64 GB of memory, under Linux. Its six performance cores have two hardware threads each, and its eight efficiency cores one each. A run with up to six threads uses one hardware thread on each of as many performance cores, and a run with one thread is said to be on one core. A run with 12 threads uses both hardware threads of the performance cores, and a run with 20 threads uses the efficiency cores as well.

\paragraph{Data.} Table~\ref{tab:data} lists the sixteen data sets with their number of points $n$, from 100,000 to one million, and their dimension $D$. Eight are real sets from the public \texttt{vtk-data} repository, two in the plane and six in three dimensions. Three of them, LiDAR 2D, LiDAR 3D and Honolulu, come from regular grids and test the treatment of ties. The synthetic sets are uniform points in the unit square and in the unit cube of ten dimensions (Uniform 2D and Uniform 10D) and mixtures of fifty Gaussian clusters in the plane (GM-2) and in ten dimensions (GM-10). The \emph{gap} of a mixture is the distance between its two closest centers, in standard deviations, and each mixture is generated with gaps 3, 10 and 30. A \emph{configuration} is one of the 96 combinations of a set and a number of threads, which is 1, 2, 4, 6, 12 or 20.

\input{table_data.tex}

\paragraph{Codes.} We ran COBRA with the default constants of Section~\ref{sec:inst}. The first of the four other codes is the package \qfm{} \citep{gagolewski2026qfm}, version 0.9.2, whose three variants (Section~\ref{sec:codes}) the package calls single-tree, sesqui-tree and dual-tree. We ran the three in every configuration with the default parameters of the package and report the fastest one. The second is ParGeo, which implements the algorithm of \citet{wang2021pargeo} and ran in 72 of the 96 configurations (Section~D7). The third is mlpack \citep{curtin2013mlpack}, version 4.8.0, which implements the algorithm of \citet{march2010}, and the fourth applies Kruskal's algorithm to the Delaunay triangulation computed by CGAL 5.4 \citep{cgal54}. The last two are sequential, and the Delaunay code ran on the six planar sets and on Dragon.

COBRA contains vector instructions written by hand, which process several points at a time. On the grid they compute the distances and insert the neighbors when the lists are built, and on the kd-tree they compute the distances of the lists and the separation certificate. The codes of \qfm{} and ParGeo leave such instructions to the compiler. We compiled all codes except mlpack, whose binary is the one distributed for Python, with GCC 11.4 and the options \texttt{-O3 -march=native}.

\paragraph{Timing.} All times are wall-clock times from the points in memory to the edges of the tree in memory, and they include the construction of every index. The library of \qfm{} sorts the edges by weight before it returns, which COBRA does not do, so we measured this sort and subtracted it. We ran each code five times in each of its configurations, in random order within one session. Each reported time is the minimum over the runs, because interference from the operating system and from heat can only lengthen a run. Section~D7 lists what the time of each code includes and the few cases with two or three runs. Counts of operations and the times of the stages of a run of COBRA come from separate runs on one core with its internal counters and clocks enabled, the \emph{profiled runs}.

\paragraph{Exactness.}\label{sec:exact} Outside the timed runs, each code writes the list of its edges on request. A checking program accepts a list if its edges form a spanning tree, if each weight equals the distance recomputed from the coordinates, and if the sorted weights equal those of a reference tree. The test remains valid when distances are tied, because all minimum spanning trees of a set of points have the same sorted weights. COBRA passed on the \numExactCobraLarge{} edge lists of the sixteen sets with the six numbers of threads, against the tree of \qfm{}, with which the trees of ParGeo and mlpack agree on every set. It also passed on \numExactCobraSmall{} edge lists of small inputs, against Prim's algorithm on all pairs of points (Section~D9).

\subsection{Comparison with the Other Codes}\label{sec:main}
\input{table_main_only.tex}

Table~\ref{tab:main} gives the times on one core and with 12 threads. We call the time of the fastest other code divided by the time of COBRA, the column $\times$ of the table, the \emph{ratio}. COBRA is faster than every other code in each of the 96 configurations. In every configuration, the fastest run of any other code takes at least \numWorstMarginPct{} percent longer than the slowest run of COBRA.

In two and three dimensions, the ratio on one core is between \numBestSerialLowMin{} and \numBestSerialLowMax{}. The fastest other code is \qfm{}, except on the three GM-2 sets, where it is the Delaunay code. With 12 threads the ratio is larger on all twelve sets, between \numBestTwelveLowMin{} and \numBestTwelveLowMax{}, and with 20 threads it is between \numBestTwentyLowMin{} and \numBestTwentyLowMax{}.

\begin{figure}[t]
\centering
\includegraphics[width=\textwidth]{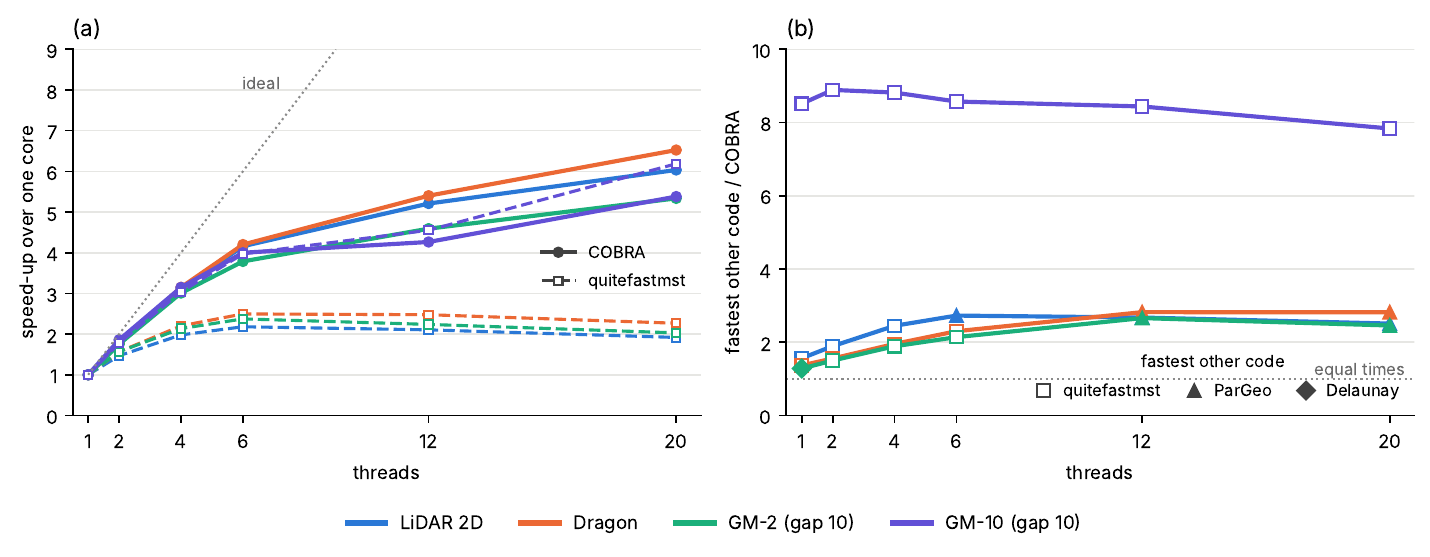}
\caption{Effect of the number of threads on LiDAR 2D, Dragon, GM-2 (gap 10) and GM-10 (gap 10). (a) Speed-up of COBRA (solid lines) and of \qfm{} (dashed lines), each relative to its own time on one core. The dotted line is the ideal speed-up. (b) Time of the fastest other code divided by the time of COBRA with the same number of threads. The marker identifies the fastest other code. We did not run ParGeo on GM-10 with 2, 4 and 6 threads.}
\label{fig:threads}
\end{figure}

The \emph{speed-up} of a code is its time on one core divided by its time with several threads (Figure~\ref{fig:threads}). With 12 threads it is \numGainCobraMin{} to \numGainCobraMax{} on the twelve sets for COBRA, \numGainPargeoMin{} to \numGainPargeoMax{} for ParGeo and \numGainQfmMin{} to \numGainQfmMax{} for \qfm{}. The construction of the kd-tree of \qfm{} is sequential and takes \numQfmFixedTwelveMin{} to \numQfmFixedTwelveMax{} percent of its time with 12 threads. The fastest other code is ParGeo on ten of the twelve sets with 12 threads and on all twelve with 20.

In ten dimensions the fastest other code is \qfm{} in every configuration, and both codes use a kd-tree. The ratio depends on the data much more than on the number of threads. It is between \numGapTenMin{} and \numGapTenMax{} on GM-10 with gaps 10 and 30, and between \numDenseTenMin{} and \numDenseTenMax{} on Uniform 10D and on GM-10 with gap 3. From one core to any other number of threads it changes by at most \numTenChangeMaxPct{} percent.

The time of mlpack is \numEachMlpackLowMin{} to \numEachMlpackLowMax{} times that of COBRA in two and three dimensions and \numEachMlpackTenMin{} to \numEachMlpackTenMax{} times in ten, and that of ParGeo in ten dimensions \numEachPargeoTenMin{} to \numEachPargeoTenMax{} times.

COBRA remains faster than \qfm{} in ten dimensions under two changes of the protocol. With the best of three other leaf sizes for the single-tree variant of \qfm{}, the smallest ratio on one core falls from \numBestSerialTenMin{} to \numLeafSerialMin{}. With medians in place of minima, the smallest ratio over the six numbers of threads falls from \numBestTenMin{} to \numMedBestTenMin{}. With both changes, on one core and with 12 threads, it is \numBothMin{}.

We measured the memory of a code as the peak resident set of its process, which includes the input. The memory of ParGeo on one core is \numMemPargeoLowMin{} to \numMemPargeoLowMax{} times that of COBRA in two and three dimensions, and in ten dimensions it is \numMemPargeoTenMin{} to \numMemPargeoTenMax{} GB where that of COBRA is \numMemCobraTenMin{} to \numMemCobraTenMax{} MB. The memory of COBRA on the sixteen sets is \numMemOverMin{} to \numMemOverMax{} times that of the single-tree and sesqui-tree variants of \qfm{} on one core and \numMemOverTwentyMin{} to \numMemOverTwentyMax{} times with 20 threads.

\subsection{Sources of the Advantage}\label{sec:time}

On one core, the rounds of \qfm{} after its first take \numQfmLaterLowMin{} to \numQfmLaterLowMax{} times as long as the rounds of COBRA after the nearest-neighbor round in two and three dimensions, and \numQfmLaterTenMin{} to \numQfmLaterTenMax{} times as long in ten. In two and three dimensions, the lists and the nearest-neighbor round of COBRA take \numListsFirstLowMin{} to \numListsFirstLowMax{} times as long as the first round of \qfm{}, in which it searches the tree for nearest neighbors, and in ten dimensions \numListsFirstTenMin{} to \numListsFirstTenMax{} times as long.

\begin{figure}[t]
\centering
\includegraphics[width=\textwidth]{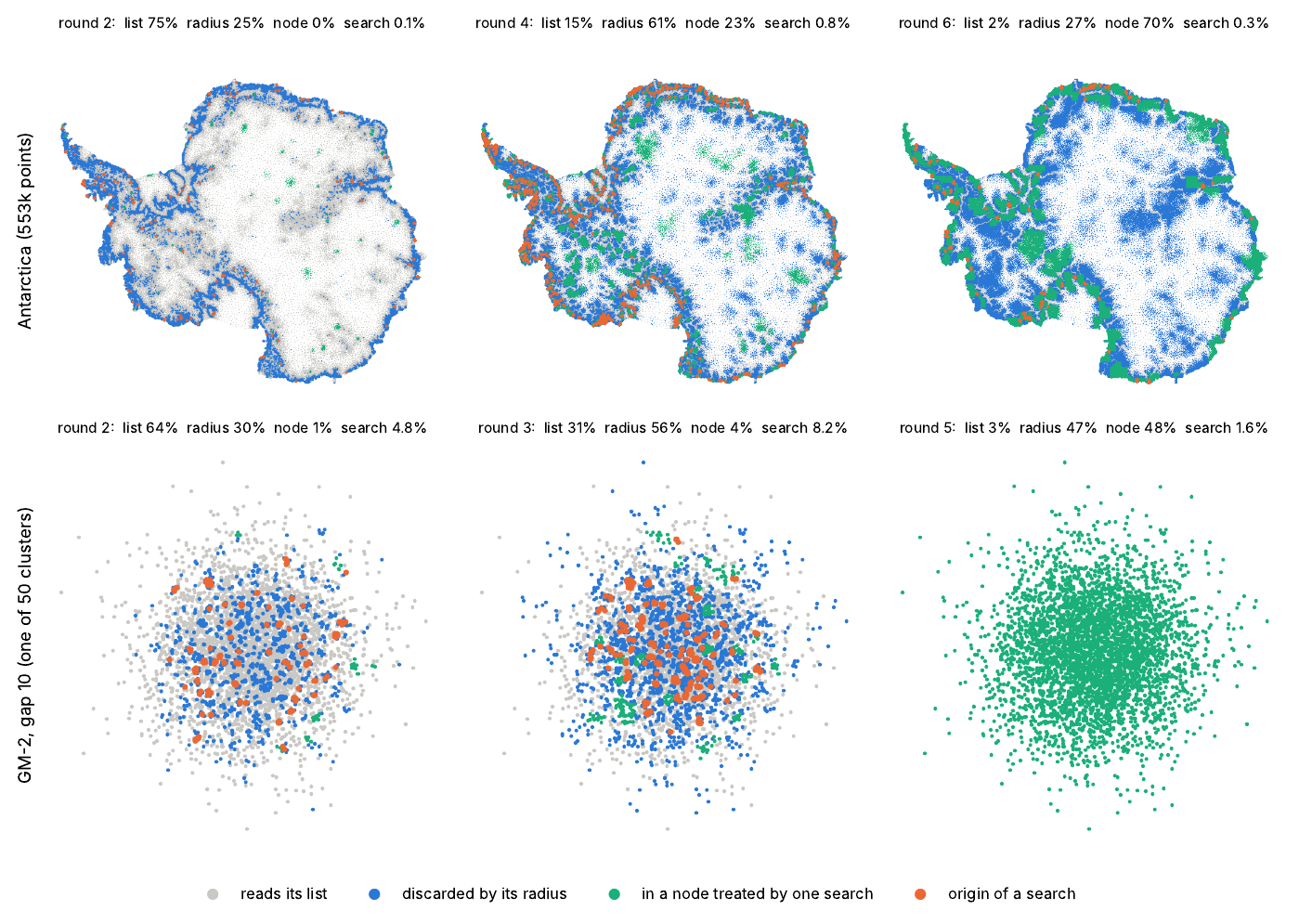}
\caption{How each point is treated in a round, on one core. The top row shows Antarctica in rounds 2, 4 and 6, and the bottom row one of the fifty clusters of GM-2 (gap 10) in rounds 2, 3 and 5. Gray points were not saturated when the round began and read their list (Lemma~\ref{lem:res}). Blue points are discarded by their radius, alone or with their node (Lemmas~\ref{lem:disc} and~\ref{lem:node}). Green points belong to a node treated by one search (Lemma~\ref{lem:node}). Orange points are the origin of a search. Points and nodes that reuse a kept alien or pair (Lemma~\ref{lem:reuse}) are counted with those that search. The percentages above each panel refer to all points of the set.}
\label{fig:rounds}
\end{figure}

The nearest-neighbor round adds \numNNMin{} to \numNNMax{} percent of the edges of the tree without a search. In round 1, the first round after it, the list gives a nearest alien (Lemma~\ref{lem:res}) for at least \numListFirstMin{} percent of the points, and in round 2 for \numListSecondMin{} to \numListSecondMax{} percent. A point whose list contains no alien is discarded by its radius, treated with its node or left to search. In Figure~\ref{fig:rounds} the radius discards most points in the middle rounds, and the nodes treat the largest share in the last rounds shown.

Over all rounds, the searches from single points number at most \numPointSearchMax{} percent of $n$ and the searches from nodes at most \numNodeSearchMax{} percent of $n$. With the certificates, at least \numNoSearchMin{} percent of the points of every set never start a search. The reuse of Lemma~\ref{lem:reuse} replaced \numMemoTotal{} searches over the rounds of the sixteen sets, whereas \numSearchTotal{} searches were made.

The lists are then the longest stage. A run of COBRA has four stages, the index, the lists, the nearest-neighbor round and the rounds that follow it. The lists take \numListsLowMin{} to \numListsLowMax{} percent of the time on one core in two and three dimensions and \numListsTenMin{} to \numListsTenMax{} percent in ten. On Uniform 10D and on GM-10 with gap 3, where the ratio in ten dimensions is smallest, the lists take at least \numDenseListsPct{} percent of the time of COBRA on one core.

The grid keeps a search local. A search reads \numRingsMin{} to \numRingsMax{} rings on average, the cell where it starts counted as the first, and it climbs on average at most \numClimbPointMax{} times from a point and \numClimbNodeMax{} times from a node. The \emph{earlier code} of the package, the version of COBRA that preceded this one (Section~D3), runs on both indexes, and on four sets of two and three dimensions its kd-tree takes \numAblTreeOneMin{} to \numAblTreeOneMax{} percent longer than its grid on one core. The comparison does not isolate the index, because the earlier code has the vector instructions on the grid only and longer lists on the kd-tree.

A variant of COBRA without the vector instructions written by hand, timed on six sets of two and three dimensions and on the four ten-dimensional sets, remains faster than every other code on the ten sets. On the six sets, the fastest other code takes \numVecWithLowOneMin{} to \numVecWithLowOneMax{} times as long as COBRA on one core and \numNoVecLowOneMin{} to \numNoVecLowOneMax{} times as long as the variant. With 20 threads the two ranges are \numVecWithLowTwentyMin{} to \numVecWithLowTwentyMax{} and \numNoVecLowTwentyMin{} to \numNoVecLowTwentyMax{}. On the four ten-dimensional sets the two ranges on one core are \numVecWithTenOneMin{} to \numVecWithTenOneMax{} and \numNoVecTenOneMin{} to \numNoVecTenOneMax{}. On the six sets COBRA takes \numVecGridOneMin{} to \numVecGridOneMax{} percent longer without the instructions on one core, and with 20 threads the median increase is \numVecGridTwentyMed{} percent. With medians in place of minima, the variant remains faster everywhere except on GM-2 with gap 30 on one core, where the Delaunay code is \numNoVecMedDelaunayPct{} percent faster.

\subsection{Ablation}\label{sec:ablation}
We built variants of COBRA in which parts are removed or replaced and timed them on six sets for the grid and on the four ten-dimensional sets for the kd-tree. A repetition of the earlier code changes its time by up to \numAblRepeatGrid{} percent on the grid and \numAblRepeatKd{} percent on the kd-tree, and we do not interpret differences of that size.

Without the separation certificate the time on one core is \numSepGapTen{} and \numSepGapThirty{} percent longer on GM-10 with gaps 10 and 30, and it changes by less than two percent on the other two sets. With a sampling rule that discards its sample, the time on one core is \numSampleOneMin{} to \numSampleOneMax{} percent longer on the four sets.

The earlier code, which has no passes, can run without marking the coarse cells as uniform (Section~D4). The node certificate then applies to the fine cells only, the leaves of the grid, and a search omits no coarse cell as uniform. The time on GM-2 with gap 10 is then \numAblNodeOne{} times as long on one core and \numAblNodeSix{} times as long with six threads. On LiDAR 2D, Dragon and Uniform 2D it changes by at most two percent.

Three parts of the grid serve the proof of Theorem~\ref{thm:cost}, namely the passes, the marking of the cells of all levels in every round and the rule for the side of the cells. The priority queue (Section~\ref{sec:grid}) acts only under caps that, in the setting of Theorem~\ref{thm:cost} and for large $n$, occur with probability at most $3n^{-2}$ (Lemmas~S3 and~S8). Against a code that marks the coarse levels only after a round with many uniform fine cells (Section~D3) and has no priority queue, COBRA takes \numQueueMedMin{} to \numQueueMedMax{} percent longer in the median of the twelve sets of two and three dimensions, depending on the number of threads, and at most \numQueueMaxPct{} percent longer. Without the passes, or with a simpler rule for the side, the time changes by less than two percent on one core. With 20 threads the largest change is on GM-2 with gap 30, where the time is \numPassTwentyMaxPct{} percent shorter without the passes and \numSideTwentyPct{} percent shorter with the simpler rule.


\section{Conclusion and Limitations}\label{sec:concl}
COBRA replaces most of the searches of Bor\r{u}vka's algorithm over a spatial index by certificates. From one round to the next it keeps a list of neighbors for every point, which it reads in place of a search. For every point whose list contains no alien it keeps a knowledge radius, which starts at the distance to the last entry of the list and rises also when a search finds no alien. The smallest of these radii serves a whole node of the index, of any size. In the round after the nearest-neighbor round the list gave a nearest alien for at least \numListFirstMin{} percent of the points, and with the certificates at least \numNoSearchMin{} percent of the points of every set never started a search. We prove it exact, also when distances are tied, for any index with the three bounds of~\eqref{eq:bounds}. On the grid it performs $O(n\log^2 n)$ operations in two and three dimensions, with probability at least $1-3n^{-2}$, for points drawn from a density that is bounded above and below on a convex set. On the sixteen data sets, with 1 to 20 threads, it was faster than every other code in each of the 96 configurations. The fastest other code took \numBestMin{} to \numBestLowMax{} times as long in two and three dimensions and \numBestTenMin{} to \numBestTenMax{} times as long in ten.

All times come from one laptop computer with at most 20 threads. No set has more than one million points or ten dimensions, and we chose the constants of COBRA on the same sets. We did not tune the other codes, did not run ParGeo in every configuration, and tested no parallel code for the Delaunay triangulation. We did not measure ArborX \citep{prokopenko2022}, a Bor\r{u}vka code designed for graphics processors. COBRA uses more memory than \qfm{} (Section~\ref{sec:main}). Without its vector instructions written by hand, COBRA remains faster than every other code on the ten sets where this variant was timed, and on the six of two and three dimensions it takes \numVecGridOneMin{} to \numVecGridOneMax{} percent longer on one core (Section~\ref{sec:time}).

The bound on the cost is asymptotic and holds for the grid under one model, which covers neither points on a surface, nor groups of points separated by empty space, nor the Gaussian mixtures. On arbitrary input no bound below quadratic holds for the grid, because all but one of the points can share one cell, and we have no bound for the kd-tree.

The lemmas of Section~\ref{sec:cert}, Theorem~\ref{thm:round} and Lemma~S1 use the distance only through its symmetry, the order and completeness of the lists and the bounds of~\eqref{eq:bounds}. The certificates therefore hold for every symmetric dissimilarity with such lists and bounds, such as the mutual reachability distance of Section~\ref{sec:codes}.

\bibliographystyle{plainnat}
\bibliography{refs}

\clearpage
\setcounter{algorithm}{0}\renewcommand{\thealgorithm}{S\arabic{algorithm}}
\begin{center}{\Large\bfseries Online Supplement}\end{center}

\noindent Sections, lemmas, theorems and algorithms cited without the letter S are those of the paper, whose notation we use, and sections cited with the letter D are those of the documentation of the replication package. The proofs assume exact arithmetic.

\section*{S1. Bor\r{u}vka's Algorithm with Tied Distances}
With tied distances the edges that the components select in one round may close a cycle, and the minimum spanning tree need not be unique. This section states the round in a form that is correct with ties and proves the two facts that the paper uses, Lemma~\ref{lem:onemin} and Corollary~\ref{cor:nn}.

A \emph{merging step} starts from a forest $F$ with at least two components. Let $m_C$ be the weight of a lightest edge leaving the component $C$, where the components and the weights $m_C$ are those of the forest at the start of the step. The components are considered in turn. When $C$ is considered, it may add to $F$ one edge of weight $m_C$ that leaves $C$, and only if the endpoints of this edge are not already connected in $F$ at that moment. Each component thus adds at most one edge, and no added edge closes a cycle.

The tree to which the added edges belong is defined from these edges. Consider a sequence of merging steps that starts from the forest without edges, and order all edges by weight. Among edges of equal weight, the edges added to $F$ come first, in the order in which they were added, and the others follow in an arbitrary fixed order. The algorithm of \citet{kruskal1956} considers the edges in a given order and adds every edge that closes no cycle with the edges already added. We call the tree that it returns under our order \emph{the MST}. \citet{kruskal1956} proves that his algorithm returns the minimum spanning tree when the weights are distinct. With ties, the same exchange argument shows that it returns a minimum spanning tree under every order of nondecreasing weight, so the MST is one.

\begin{lemmaS}[one lightest edge per component]\label{lem:onemin}
Every edge added to $F$ by a sequence of merging steps that starts from the forest without edges belongs to the MST.
\end{lemmaS}
\begin{proof}
Let $T$ be the MST. Suppose that the statement is false, and let $e=(x,y)$ be the first edge added to $F$ that is
not in $T$. Let $C$ be the component that added $e$ and $F_0$ the forest at the start of that merging step, with $x\in C$.
Kruskal's algorithm rejected $e$, so $T$ contains a path from $x$ to $y$ whose edges precede $e$ in the order. Every
edge of $F_0$ is in $T$, by the choice of $e$. Because $T$ is a tree, the part of this path between two points of
one component of $F_0$ consists of edges of $F_0$.

We follow the path from $x$. Its first edge $f$ that leaves $C$ has weight at least $m_C$, which is the weight of
$e$, and at most that weight, because $f$ precedes $e$. The two weights are equal, so $f$ was added to $F$ before
$e$, by the definition of the order. No edge of $F_0$ leaves $C$, so $f$ was added in the same merging step, and not by $C$, which adds at most one edge. It was therefore added by the component $C'$ of $F_0$ that contains its other endpoint,
and $m_{C'}$ is the weight of $e$. If $y\notin C'$, the path leaves $C'$ by another edge, and the same argument
applies to that edge and to $C'$. Repeating it until the path reaches $y$, we find that every edge of the path was
in $F$ before $e$ was considered. The endpoints of $e$ were then already connected, and $e$ was not added, which is a contradiction.
\end{proof}

Any procedure whose rounds are merging steps therefore adds only edges of the MST. The proof uses only that every component has an edge leaving it, so the lemma holds, with the same definitions, for every connected graph with weighted edges. Phase C of COBRA is a merging step, because each component adds at most one edge, of the weight of its candidate, which is $m_C$ by Theorem~\ref{thm:round} and Proposition~\ref{prop:hyp}, and no edge that closes a cycle. The nearest-neighbor round is one as well.

\begin{corollaryS}[nearest-neighbor round]\label{cor:nn}
Starting from the forest without edges, let each point $i$ in turn add the edge to one of its nearest neighbors,
unless the endpoints of that edge are already connected. The edges added belong to the MST.
\end{corollaryS}
\begin{proof}
Every component is a single point, and the edge from a point to one of its nearest neighbors is a lightest edge leaving that point. The procedure is therefore a merging step, and Lemma~\ref{lem:onemin} applies.
\end{proof}

\section*{S2. The Search on the Grid}

This section states the search of Section~\ref{sec:grid} in full, beginning with its rules of omission, and proves Lemma~\ref{lem:cover}. A search from a point $i$ omits a cell in three cases. The cell is marked uniform in the component of the point, its lower bound is at least the smallest distance found, or its upper bound is less than $\rho_i$. The search descends into the other cells and applies the same rules to their children.

A search from a node omits a cell that is marked uniform in the component of the node. It also omits a cell whose lower bound to the node is at least the smallest distance found, and it descends into the others by pairs of cells, one inside the node and one outside it. A pair is omitted when the lower bound between its two cells is at least that distance. In the node the search omits the cells whose smallest radius, and the points whose radius, is at least that distance. For a pair of fine cells it compares each point $i$ of the cell inside the node with the other cell. That cell is omitted for $i$ when its lower bound is at least that distance. It is omitted as well when its upper bound is less than $r_i$, because every point closer to $i$ than $r_i$ is in $L_i$, which contains no alien. Before a first alien is found, the search bound $b$ takes the place of the smallest distance found in all these rules.

\paragraph{Proof of Lemma~\ref{lem:cover}.} The lemma states that the rings 0 to $R'-1$ of the parent $c'$ of a cell $c$ of level $m$ are contained in the rings 0 to $R$ of $c$ when $R'\le\lfloor(R+1)/2\rfloor$. Consider one coordinate, in which $c$ has the integer coordinate $x$ and $c'$ the coordinate $\lfloor x/2\rfloor$. The rings 0 to $R'-1$ of $c'$ cover the cells of level $m$ with coordinates from $2\lfloor x/2\rfloor-2(R'-1)$ to $2\lfloor x/2\rfloor+2R'-1$, and the rings 0 to $R$ of $c$ cover those from $x-R$ to $x+R$. The first interval is contained in the second if $2R'-1\le R$ when $x$ is even and if $2R'-2\le R-1$ when $x$ is odd. Both conditions are $R'\le(R+1)/2$. The same holds in every coordinate, and the border of the grid clips both blocks alike. \qed

\medskip
Algorithm~\ref{alg:ring} states the whole search, with the rule that ends it in line 4 and the climb in line 9.

\begin{algorithm}[!ht]\linespread{1.0}\selectfont\small
\caption{Search on the grid from a point or from a node}\label{alg:ring}
\begin{algorithmic}[1]
\Require a point or a node $q$ of a component $C$, the cell $c$ of level $m$ that is $q$ or contains $q$, a search bound $b$, and the parameter $R_0\ge1$ of Section~\ref{sec:grid}
\Ensure the nearest alien of $q$ at distance less than $b$ (for a node, the closest pair), if one exists
\State $\mathrm{best}\leftarrow b$; $r_s\leftarrow 0$; $r_e\leftarrow R_0$
\Loop
  \For{$r=r_s,\dots,r_e$}
     \State \textbf{if} $r\ge1$ and $(r-1)H_m\ge\mathrm{best}$ \textbf{then return} the alien found, if any
     \ForAll{occupied cells $c''$ of level $m$ in ring $r$ of $c$}
        \State \textbf{if} $c''$ is omitted by the rules of omission stated above \textbf{then} continue
        \State descend into $c''$ with the same rules and scan the points of its cells of level 0, updating $\mathrm{best}$
     \EndFor
  \EndFor
  \If{$m$ is not the highest level}
     \State $c\leftarrow$ parent of $c$; $m\leftarrow m+1$; $r_s\leftarrow\lfloor (r_e+1)/2\rfloor$; $r_e\leftarrow r_s+R_0-1$ \Comment{Lemma~\ref{lem:cover} of the paper}
  \Else{} \textbf{return} the alien found, if any
  \EndIf
\EndLoop
\end{algorithmic}
\end{algorithm}

In a pass whose cap is at least $\tau=h(\log_2n)^{3/4}$, a search from a node $\nu$ of a closed component $C$ keeps pairs of cells in a priority queue ordered by their lower bound (Section~\ref{sec:grid}). Each pair has one cell inside $\nu$ and one outside. The search reads the rings in the order of Algorithm~\ref{alg:ring}, with the same test before each ring, and a cell of a ring that is not omitted enters the queue as a pair with the node. The search \emph{opens} a pair when it removes it from the queue. An opened pair is replaced in the queue by its children that are not omitted, and a pair whose two cells are of level at most 1 is given to the descent of Algorithm~\ref{alg:ring}, which compares its points. After ring $r$ of level $m$ has been read, every point of a cell not yet read is at distance at least $rH_m$ from $\nu$. Before each ring the search opens, in order of lower bound, the pairs whose lower bound is less than this distance and less than the smallest distance found. Here and below, the search bound $b$ takes the place of the smallest distance found while no pair of points has been found. After the last ring it opens the pairs that remain with a lower bound below the smallest distance found, and it returns only when no such pair remains. When the search returns, a cell that no ring has read is at least as far from $\nu$ as the smallest distance found, by the test before each ring, and no pair with a smaller lower bound remains in the queue. The rules of omission reject no pair of cells that holds a point of $\nu$ and a point outside $C$ closer than that distance, so every such pair of points has been compared. The search thus returns a closest pair between $\nu$ and the points outside $C$ if one lies at distance less than $b$, and nothing otherwise, which is the result that Section~\ref{sec:node} states for a search from a node.

\section*{S3. The Hypothesis of Theorem~\ref{thm:round} and Several Threads}

Theorem~\ref{thm:round} assumes that, when phase B ends, every saturated point has offered an edge to a nearest alien or has a radius of at least the candidate of its component. This section proves that Algorithm~\ref{alg:cobra} reaches this state in every round, with any number of threads.

Fix a round in which the forest has more than one component. Each thread keeps its own candidate for a component $C$. After phase A the threads also share one value for $C$, which starts at the smallest of their candidates and which a thread lowers when it offers a lighter edge (Section~\ref{sec:par}). We write $B_C$ for the smallest weight among the edges offered to $C$ so far by all threads, as in Section~\ref{sec:overview}. Before a test or a search, a thread reads a value $\beta$ for $C$, the smaller of its own candidate and the shared value. This value is infinite or the weight of an edge offered to $C$, so $\beta\ge B_C$, and the thread uses it in place of $B_C$ in the procedure \textsc{Treat}. The search bound of a thread can therefore exceed $B_C$. Lemma~\ref{lem:bounded} and the search from a node of Section~\ref{sec:node} do not use $b\le B_C$, so they hold for every such search bound. With one thread, $\beta=B_C$.

The values that COBRA keeps for the points and the nodes are valid at all times.

\begin{lemmaS}[valid state]\label{lem:state}
At every moment of every round, the radius $\rho_i$ of every point $i$ marked as saturated is a knowledge radius of $i$. An alien kept for $i$ that is still an alien of $i$ is a nearest alien of $i$. A pair $(i,p)$ kept for a node $\nu$ that is uniform in $C$, with $p$ outside $C$, is a closest pair between $\nu$ and the points outside $C$.
\end{lemmaS}
\begin{proof}
The radius of $i$ is set to $r_i$ when $i$ is marked as saturated, and $r_i$ is a knowledge radius of $i$ (Section~\ref{sec:radius}). Later the radius is assigned only after a search from $i$ or from a node that contains $i$, and the value assigned is the distance found or the search bound. Both are knowledge radii of $i$, by Lemma~\ref{lem:bounded} for a search from $i$, and by Lemma~\ref{lem:node}(ii) and the two paragraphs that follow it for a search from a node. These results require that the radii used by the search be knowledge radii, which holds by induction on the assignments. A smallest radius of a node computed earlier in the round is at most the current one, because no radius decreases, so it omits nothing wrongly. A knowledge radius of $i$ remains one in all later rounds, by the first property of Section~\ref{sec:overview}.

An alien is kept for $i$ only when a search from $i$ has found it, and it is then a nearest alien of $i$ by Lemma~\ref{lem:bounded}. It remains one while it is an alien of $i$, by Lemma~\ref{lem:reuse}. A pair is kept for $\nu$ only when a search from $\nu$ has found it, and it is then a closest pair between $\nu$ and the points outside the component of $\nu$ (Sections~\ref{sec:node}, \ref{sec:kd} and~S2). Components only merge, so the points outside that component only become fewer, and the pair remains a closest one while $p$ is among them.
\end{proof}

Every treatment of a point then ends in one of two outcomes, and the passes turn the second into the first.

\begin{propositionS}\label{prop:hyp}
Phase B ends. When it ends, every saturated point $i$ of every component $C$ has offered an edge to a nearest alien or has $\rho_i\ge B_C$.
\end{propositionS}
\begin{proof}
\emph{Step 1, the outcomes of one treatment.} Let $i$ be a saturated point of a component $C$, treated in pass $k$, alone or in its node $\nu$. We show that, when the treatment ends, (O1) the point $i$ has offered an edge to a nearest alien or $\rho_i\ge B_C$, or (O2) the component $C$ is closed and $\rho_i\ge t_k$. We follow the procedure \textsc{Treat}. If $i$ is discarded, then $\rho_i\ge\beta\ge B_C$, and if $\nu$ is discarded, then $\rho_i\ge\rho_\nu\ge\beta\ge B_C$. If $i$ offers its kept alien, the alien is a nearest one by Lemma~\ref{lem:state}. If $\nu$ offers its kept pair, of distance $s$, then $B_C\le s$ after the offer, and $\rho_i\ge s$, because the search that found the pair raised the radii of the points of $\nu$ to $s$ and no radius decreases. In these four cases (O1) holds. Otherwise the search bound is $b=\beta$, or $b=t_k<\beta$ in a closed component. A point that is not searched, alone or in its node, has $\rho_i\ge b$, which is (O1) if $b=\beta$ and (O2) if $b=t_k$, the case of a deferred point or node. A search from $i$ that finds an alien offers an edge to a nearest alien (Lemma~\ref{lem:bounded}), which is (O1). A search from $\nu$ that finds a pair at distance $s$ offers it and raises $\rho_i$ to at least $s$, so $\rho_i\ge s\ge B_C$, which is (O1). A search that finds nothing raises $\rho_i$ to at least $b$. If $b=\beta$, then $\rho_i\ge B_C$ and (O1) holds, and if $b=t_k$, then (O2) holds.

\emph{Step 2, phase B ends.} Let $C$ be a closed component, $m_C$ the weight of the lightest edge leaving it, and $k^*$ the first pass with $t_{k^*}>m_C$, which exists because the caps double. All points of $C$ are saturated, because $C$ is closed. Suppose first that pass $k^*$ takes place and that $k^*=0$ or $C$ is pending after pass $k^*-1$, so that the pass treats every point of $C$, alone or in its node. Let $i$ be a point of $C$ on that edge, so that its nearest alien is at distance $m_C$ and no point of $C$ has a closer alien. By Lemma~\ref{lem:state}, $\rho_i\le m_C<t_{k^*}$, and a node $\nu$ that contains $i$ and is treated as a whole has $\rho_\nu\le\rho_i$. Neither $i$ nor $\nu$ is therefore deferred. If the treatment discards $i$, then $B_C\le\beta\le\rho_i\le m_C$, and if it discards $\nu$, then $B_C\le\beta\le\rho_\nu\le m_C$. By Lemma~\ref{lem:state}, an alien kept for $i$ that is still an alien of $i$ is a nearest alien of $i$, and a pair kept for $\nu$ whose second point is outside $C$ is a closest pair between $\nu$ and the points outside $C$. If the treatment offers one of them, the edge offered therefore has weight $m_C$. Otherwise it searches under the search bound $b=\min(\beta,t_{k^*})$. If $\beta\le m_C$, then $B_C\le m_C$ already. If $\beta>m_C$, then $b>m_C$, and the search finds an alien or a pair at distance $m_C$ and offers it. In every case $B_C\le m_C<t_{k^*}$ after the treatment, so $C$ is not pending after pass $k^*$. In the remaining case, pass $k^*$ does not take place or $C$ is not pending after pass $k^*-1$, so $C$ was not pending after an earlier pass. A component that is not pending after a pass is not pending after any later pass, because $B_C$ never increases and the caps grow. The forest has finitely many components, so some pass leaves no component pending, and phase B ends with the first such pass.

\emph{Step 3, the state when phase B ends.} Outcome (O1) persists until phase B ends, because an offer is not withdrawn, $B_C$ never increases and no radius decreases. Pass 0 treats every saturated point. In a component that is not closed, outcome (O2) cannot occur, so (O1) holds after pass 0. Let $C$ be closed, and let $k$ be the last pass before which $C$ is pending, or $k=0$ if $C$ is never pending. This pass treats every point of $C$, and after it the component is not pending, so $B_C\le t_k$. Every point $i$ of $C$ ends pass $k$ with (O1) or with (O2). In the second case $\rho_i\ge t_k\ge B_C$, and this inequality persists for the same reason as (O1). The code treats a whole leaf again when one of its saturated points belongs to a pending component, so a point of another component may be treated again in a later pass. Step 1 holds for that treatment, and what was established before it persists.
\end{proof}

Theorem~\ref{thm:round} therefore applies to every round of Algorithm~\ref{alg:cobra}.

The proofs above hold for any number of threads, by three properties of the parallel code. The value $\beta$ that a thread reads is never below $B_C$. A component is marked as closed after phase A and tested for pending after each pass, while no thread treats a point, and the value tested is then $B_C$ itself. The points and nodes treated in a pass are disjoint, because the procedure \textsc{Treat} descends from the root and does not descend below a node that it treats as a whole. During a pass, a thread reads or writes the radius, the kept alien and the queue of a point only while it treats that point or a node that contains it, and the pair kept for a node only while it treats that node. None of these values is therefore written by one thread while another thread reads or writes it. With tied distances, the edge that remains for a component depends on the assignment of the points to the threads. Two parallel runs can therefore return different trees, each a minimum spanning tree.

The parallel forms of the nearest-neighbor round and of phase C add the edges of one sequential pass. In both steps every vertex $x$, a point or a component, has chosen at most one edge, to a vertex $f(x)$. A sequential pass over the vertices in increasing order adds the edge of $x$ unless $x$ and $f(x)$ are already connected by the edges that the pass has added before. This is the test of the merging step, because the vertices are the components at the start of the step. Consider the graph on these vertices that has one edge between $x$ and $f(x)$ for every vertex $x$ that has chosen an edge, so that two vertices that have chosen each other are joined by two edges, which form a cycle. Each connected part of this graph has at most one cycle, because it has no more edges than vertices. An edge outside the cycle is never refused, because no other path of chosen edges joins its endpoints. On the cycle the pass refuses exactly one edge, that of the vertex of the cycle that comes last in the order, because only then are all the other edges of the cycle present. The parallel code follows $f$ from every vertex until it reaches a vertex without an edge or the cycle, finds the last vertex of the cycle, and adds every edge except the edge of that vertex. It therefore adds the edges of the sequential pass, and when a walk is long the code runs the sequential pass itself. This pass is a merging step, because the edge of a point leads to a nearest neighbor (Corollary~\ref{cor:nn}) and the edge of a component has the weight of its candidate, which is the weight of a lightest edge leaving it by Theorem~\ref{thm:round} and Proposition~\ref{prop:hyp}. Lemma~\ref{lem:onemin} therefore applies.

\section*{S4. Proof of Theorem~\ref{thm:cost}}

Throughout this section $D$ is 2 or 3. In the model of Theorem~\ref{thm:cost}, the points $X_1,\dots,X_n$ are independent with a density $f$ on a bounded convex set $\Omega\subset\mathbb{R}^D$ with nonempty interior, and $0<f_{\min}\le f\le f_{\max}$ on $\Omega$. We write $\log$ for the natural logarithm, $\Delta$ for the diameter of $\Omega$, $\kappa=\mathrm{vol}(\Omega)/\Delta^D$ and $\varepsilon_n=c_0(\log n/n)^{1/D}$, with the constant $c_0$ that Lemma~\ref{lem:good} fixes. Lemma~\ref{lem:good} gives an event of probability at least $1-3n^{-2}$, the good event, on which the side of the cells is of order $n^{-1/D}$ and the number of points in a small ball is controlled. Lemma~\ref{lem:cons} draws from it that every point has a short list, that every component has a short leaving edge and that a fine cell holds $O(\log n)$ points. Lemmas~\ref{lem:levels} and~\ref{lem:search} bound the cost of one search by its search bound and by the number of points near the point or node where it starts. Lemma~\ref{lem:outside} bounds the work of a round outside its searches, Lemma~\ref{lem:round} sums the bounds of Lemma~\ref{lem:search} over the searches of a round, and Lemma~\ref{lem:build} bounds the index and the lists. Lemma~\ref{lem:levels} and the first bound of Lemma~\ref{lem:search} hold for every set of points, for a search without the priority queue, and all other statements are made on the good event.

The list length $K$, the target occupancy $\theta\ge1$ and the number of threads are constants, and $R_0=2$. An operation is an arithmetic operation, a comparison, a memory access or the lookup of a cell. The proof concerns Algorithm~\ref{alg:cobra} without the limits of the implementation, which stores the coordinates of the cells in machine integers and therefore has a smallest side and a largest number of passes (Section~D6). The letters $c$ and $n_0$, with or without an index, denote positive constants that depend only on $D$, $K$, $\theta$, the number of threads and the model, and $c_D$ depends only on $D$. A constant whose value plays no role in the conclusion is not computed. We write $\log^+x=\max(\log_2x,0)$ and $B(z,x)$ for the ball of radius $x$ centered at $z$. The side of a cell of level $m$ is $H_m=2^mh$, and $\Lambda$ is the number of levels. Only occupied cells are stored, and a \emph{stored cell} is an occupied cell of any level. For a point $i$ and a number $x>0$, $N_i(x)$ is the number of points within distance $x$ of $i$, the point $i$ included.

An \emph{origin} is the point or the node from which a search starts. For a point origin $i$ we write $A$ for the fine cell of $i$ and $m_0=0$. For a node origin, $A$ is the node and $m_0$ its level. In both cases $|A|$ is the number of points of the origin, which is 1 for a point origin, and $a_m$ is the cell of level $m\ge m_0$ that contains $A$. The search under a search bound $b$ reads the rings 0, 1 and 2 of $a_{m_0}$ and then, for $m=m_0+1,m_0+2,\dots$, the rings 1 and 2 of $a_m$ (Algorithm~\ref{alg:ring}). During a search, $\gamma$ is the smallest distance found so far, or $b$ if nothing has been found, so $\gamma$ only decreases. It is the variable $\mathrm{best}$ of Algorithm~\ref{alg:ring}. Before ring $r\ge1$ of level $m$ the search stops if $(r-1)H_m\ge\gamma$. Each stored cell read in a ring is given to a descent, unless a test of omission rejects it. The descent of a search from a point enters cells. The descent of a search from a node enters pairs $(u,v)$ of cells, with $u$ a stored cell inside $A$ and $v$ a stored cell that descends from the cell read in the ring. It divides $v$ when the level of $v$ is at least that of $u$, and $u$ otherwise, so the levels of $u$ and $v$ differ by at most one once $u\ne A$. A cell or a pair is \emph{entered} when it has passed the tests of omission, which are made before the descent continues into it. It is entered \emph{from level $m$} when the cell of the ring from which the descent reached it has level $m$.

The proof uses the following properties of the algorithm, which Sections~\ref{sec:cert} and~\ref{sec:grid} and Sections~S2 and~S3 establish.
\begin{enumerate}
\item[(P1)] A test of omission rejects only cells, points and pairs that contain no alien of the origin closer than $\gamma$. After a search without the priority queue has read the rings up to ring $r$ of level $m$, $\gamma$ is therefore at most the distance from the origin to its nearest alien in the block of rings 0 to $r$ of $a_m$, whenever that distance is less than $b$.
\item[(P2)] The cells are marked as uniform, or not, on all levels in every round, and a search omits a cell that is uniform in the component of its origin. Every cell that a descent enters on the side opposite to the origin, that is, a cell entered by the descent of a search from a point or the cell $v$ of a pair, therefore contains an alien of the origin.
\item[(P3)] A value that a thread reads for the candidate of a component is infinite or the weight of an edge leaving the component. During phase B the values that the threads read for one component never increase in time, because the shared value of Section~S3 is at most the candidate of every thread and is only lowered. They are at most the candidate that phase A left.
\end{enumerate}

The rule for the side of the cells uses the largest side $e_{\max}$ of the bounding box of the points and the occupancy $o(h)$ of the grid of side $h$, that is, $n$ divided by the number of occupied fine cells. The code starts from $h_0=1.000001\,e_{\max}(\theta/n)^{1/D}$ and stops with $h=h_\ell$ when $|o(h_\ell)-\theta|<0.2\,\theta$ or $\ell=16$. Otherwise it computes a new side $h_{\ell+1}$. It computes the factor $(\theta/o(h_\ell))^{1/\eta}$ and limits it to the interval from $1/32$ to $32$. Here $\eta=D$, except that for $\ell=1,2$ it is the slope $\log(o(h_\ell)/o(h_{\ell-1}))/\log(h_\ell/h_{\ell-1})$ when this slope lies strictly between $1/2$ and $2D$. The code keeps the largest side tried with an occupancy below $\theta$ and the smallest side tried with an occupancy of at least $\theta$. When both exist and the first is smaller than the second, and the side given by the factor is not strictly between them or $\ell\ge3$, the new side is instead interpolated strictly between the two. The proof uses two properties of this rule. First, $h_{\ell+1}$ is $h_\ell$ times a factor of at least $1/32$, or it lies strictly between two sides already tried. Second, in the first case a factor larger than one is at most $(\theta/o(h_\ell))^2$ and occurs only when $o(h_\ell)<\theta$.

\begin{lemmaS}[good event]\label{lem:good}
There are constants $c_0$ to $c_4$ and $n_0$ such that, for $n\ge n_0$, the following four statements hold together with probability at least $1-3n^{-2}$. We call their conjunction the \emph{good event}.
\begin{enumerate}
\item[(G0)] The side satisfies $c_1n^{-1/D}\le h\le c_2n^{-1/D}$, and the grid covers a box of side at most $2\Delta$.
\item[(G1)] Every ball $B(z,\varepsilon_n/4)$ with $z\in\Omega$ contains at least $K+1$ points of the sample.
\item[(G2)] Every ball of radius $4\varepsilon_n$ that contains a point of the sample contains at most $c_3\log n$ points of the sample.
\item[(G3)] With $x_{\max}=4\varepsilon_n/\sqrt D$, the inequality $\sum_iN_i(x)\le c_4\,n\,(1+nx^D)$ holds for every $x$ with $0<x\le x_{\max}$ at once.
\end{enumerate}
\end{lemmaS}
\begin{proof}
\emph{A fact about convex sets.} For $z\in\Omega$ and $0<x\le\Delta$, the set $\Omega\cap B(z,x)$ has volume at least $\kappa x^D$. Indeed, the set $z+(x/\Delta)(\Omega-z)$ has volume $(x/\Delta)^D\mathrm{vol}(\Omega)=\kappa x^D$. Each of its points is $z+(x/\Delta)(y-z)$ with $y\in\Omega$, a convex combination of $z$ and $y$, hence a point of $\Omega$, and it lies within $(x/\Delta)|y-z|\le x$ of $z$.

\emph{Upper bound of (G0).} The points lie in $\Omega$, so $e_{\max}\le\Delta$. Let $n\ge2^D\theta$. A grid has at most $n$ occupied cells, so $o(h)\ge1$ for every $h$. We show by induction that every side tried is at most $2\theta^2e_{\max}n^{-1/D}$. This holds for $h_0$, because $\theta\ge1$. A new side that is not larger than a side already tried satisfies the bound, which covers the sides between two sides already tried and the factors of at most one. There remains a factor larger than one, with $o=o(h_\ell)<\theta$. The grid of side $h_\ell$ has at most $(e_{\max}/h_\ell+1)^D$ cells, so $n/o\le(e_{\max}/h_\ell+1)^D$, that is, $h_\ell\le e_{\max}o^{1/D}/(n^{1/D}-o^{1/D})$. With $1\le o<\theta$,
\[
h_{\ell+1}\le h_\ell(\theta/o)^2\le\frac{\theta^2e_{\max}o^{1/D-2}}{n^{1/D}-\theta^{1/D}}\le2\theta^2e_{\max}n^{-1/D},
\]
because $o^{1/D-2}\le1$ and $n^{1/D}\ge2\theta^{1/D}$. Hence $h\le c_2n^{-1/D}$ with $c_2=2\theta^2\Delta$.

\emph{Lower bound of (G0).} Let $w$ be the largest extent of $\Omega$ along a coordinate axis, which we call the long axis, so that $w\ge\Delta/\sqrt D$. Take points $y$ and $y'$ of $\Omega$ within $w/8$ of points of the closure of $\Omega$ with the smallest and the largest coordinate on the long axis. By the fact above, the points of $\Omega$ within $w/8$ of $y$ form a set of volume at least $\kappa(w/8)^D$, and their coordinates on the long axis are within $w/4$ of the smallest one. The same holds around $y'$ and the largest one. The probability that one of the two sets contains no point of the sample is at most $2(1-f_{\min}\kappa(w/8)^D)^n$, which is at most $2\exp(-cn)$ for a constant $c$ and at most $n^{-2}$ for $n\ge n_0$. Otherwise two points of the sample have coordinates on the long axis that differ by at least $w/2$, so $e_{\max}\ge\Delta/(2\sqrt D)$ and $h_0\ge(\Delta/(2\sqrt D))\,\theta^{1/D}n^{-1/D}$. By the first property of the rule, a new side is at least $h_\ell/32$ or is larger than a side already tried. By induction $h_\ell\ge32^{-\ell}h_0$ for every $\ell\le16$, which gives $h\ge c_1n^{-1/D}$. The grid has $\lfloor e/h\rfloor+1$ cells along an axis on which the bounding box has side $e\le e_{\max}$. It therefore covers a box of side at most $e_{\max}+h\le\Delta+c_2n^{-1/D}\le2\Delta$ for $n\ge n_0$.

\emph{(G1) and (G2).} Let $Z$ be a maximal subset of $\Omega$ whose points are pairwise more than $\varepsilon_n/8$ apart. The sets $\Omega\cap B(z,\varepsilon_n/16)$, $z\in Z$, are disjoint, and each has probability at least $f_{\min}\kappa(\varepsilon_n/16)^D$ by the fact above, so $Z$ has at most $n$ points for $n\ge n_0$. For (G1), let $z\in\Omega$ and choose $z'\in Z$ with $|z-z'|\le\varepsilon_n/8$. Then $B(z',\varepsilon_n/8)\subset B(z,\varepsilon_n/4)$. The number of points of the sample in $B(z',\varepsilon_n/8)$ is binomial with mean at least $\lambda=f_{\min}\kappa(c_0/8)^D\log n$. By the Chernoff bound it is at most $\lambda/2$ with probability at most $\exp(-\lambda/8)$. We choose $c_0$ with $f_{\min}\kappa(c_0/8)^D\ge32$. Then $\exp(-\lambda/8)\le n^{-4}$, the union over $Z$ has probability at most $n^{-3}\le n^{-2}/2$, and $\lambda/2\ge K+1$ for $n\ge n_0$. For (G2), let a ball of radius $4\varepsilon_n$ contain a point $y$ of the sample. The ball is contained in $B(y,8\varepsilon_n)$ and, with $z'\in Z$ at distance at most $\varepsilon_n/8$ from $y$, in $B(z',9\varepsilon_n)$. The number of points of the sample in $B(z',9\varepsilon_n)$ is binomial with mean at most $\lambda'=f_{\max}\omega_D(9c_0)^D\log n$, where $\omega_D$ is the volume of the unit ball. Let $\lambda''=\max(\lambda',12\log n)$. By the Chernoff bound the number exceeds $2\lambda''$ with probability at most $\exp(-\lambda''/3)\le n^{-4}$, and the union over $Z$ has probability at most $n^{-2}/2$. We take $c_3=2\max(f_{\max}\omega_D(9c_0)^D,12)$.

\emph{(G3).} Fix $x'$ with $0<x'\le x_{\max}$ and the grid of cubic cells of side $x'$ with a corner at the origin of the coordinates, which does not depend on the sample. Let $N_g$ be the number of points of the sample in its cell $g$. Two points within $2x'$ of each other lie in two cells of a common block of $5^D$ cells. Writing $g\sim g'$ when $g'$ is in the block of $g$,
\[
\sum_iN_i(2x')\le\sum_g\sum_{g'\sim g}N_gN_{g'}\le\sum_g\sum_{g'\sim g}\frac{N_g^2+N_{g'}^2}{2}=5^D\sum_gN_g^2.
\]
Each $N_g$ is binomial with parameters $n$ and $p_g\le f_{\max}x'^D$, and $\sum_gp_g=1$, so the expectation of $\sum_gN_g^2$ is at most $n+n^2f_{\max}x'^D$. Let $\Gamma=c_3\log n$ and $Q=\sum_g\min(N_g,\Gamma)^2$. Moving one point of the sample changes at most two of the numbers $N_g$, each by one, and $\min(N,\Gamma)^2$ changes by at most $2\Gamma$ when $N$ changes by one, so $Q$ changes by at most $4\Gamma$. Because $Q\le\sum_gN_g^2$, its expectation is at most $n+n^2f_{\max}x'^D$. By the bounded differences inequality, $Q$ exceeds its expectation by $n$ or more with probability at most $\exp(-2n^2/(16\Gamma^2n))=\exp(-n/(8\Gamma^2))$. A cell of side $x'\le x_{\max}$ has a diameter of at most $4\varepsilon_n$, so on (G2) every cell has at most $\Gamma$ points and $Q=\sum_gN_g^2$. On (G2) and outside this exceptional event,
\[
\sum_iN_i(2x')\le5^Dn\,(2+nf_{\max}x'^D).
\]
We apply this to the values $x_j=2^jn^{-1/D}$, $j=0,1,\dots$, up to the last one that is at most $x_{\max}$. There are $O(\log\log n)$ of them, and the union of their exceptional events has probability at most $n^{-2}$ for $n\ge n_0$. For $n^{-1/D}\le x\le x_{\max}$ choose $j$ with $x/2<x_j\le x$, so that $N_i(x)\le N_i(2x_j)$. For $x<n^{-1/D}$ use $j=0$, for which $nx_0^D=1$. This gives (G3) with $c_4=5^D(2+f_{\max})$. The values $x_j$ do not depend on the sample, so the inequality holds for every $x$ at once, in particular for values that depend on the sample through $h$.

The three failures, of (G0), of (G1) or (G2), and of (G3) when (G2) holds, have probability at most $n^{-2}$ each.
\end{proof}

\begin{lemmaS}[consequences]\label{lem:cons}
On the good event, for $n\ge n_0$, the following hold.
\begin{enumerate}
\item[(C1)] Every point $i$ has $r_i\le \varepsilon_n/4$.
\item[(C2)] For every nonempty proper subset $U$ of the points there are $p\in U$ and $q\notin U$ with $d(p,q)\le3\varepsilon_n/4$.
\item[(C3)] The side satisfies $(\varepsilon_n/h)^D\le(c_0/c_1)^D\log n$ and $\sqrt D\,h\le \varepsilon_n$. Every fine cell contains at most $c_3\log n$ points, and $\Lambda\le\log_2(2\Delta/h)+2=O(\log n)$.
\end{enumerate}
\end{lemmaS}
\begin{proof}
For (C1), the ball $B(X_i,\varepsilon_n/4)$ contains $X_i$ and at least $K$ other points, by (G1). For (C2), take $p'\in U$ and $q'\notin U$. The segment from $p'$ to $q'$ lies in $\Omega$, which is convex. Mark points $y_0=p',y_1,\dots,y_N=q'$ on it with consecutive distances of at most $\varepsilon_n/4$. By (G1) each $y_j$ has a point $z_j$ of the sample within $\varepsilon_n/4$, with $z_0=p'$ and $z_N=q'$. Consecutive points $z_j$ are within $3\varepsilon_n/4$ of each other, and for some $j$ the point $z_j$ is in $U$ and $z_{j+1}$ is not. For (C3), the first claim follows from the lower bound of (G0), and the second holds for $n\ge n_0$ because $\varepsilon_n/h\ge(c_0/c_2)(\log n)^{1/D}$ by its upper bound. A fine cell that contains a point $y$ of the sample lies in $B(y,\sqrt D\,h)\subset B(y,4\varepsilon_n)$, so (G2) applies. The number of levels is bounded because the highest level has one cell and the grid covers a box of side at most $2\Delta$.
\end{proof}

For the next two lemmas, fix a search with origin $A$ and search bound $b$ that follows Algorithm~\ref{alg:ring} without the priority queue of Section~S2. Let $s_A$ be the smallest distance from a point of the origin to an alien, and $\phi=\min(s_A,b)$.

\begin{lemmaS}[levels and multiplicity]\label{lem:levels}
For every set of points, the search has the following two properties.
\begin{enumerate}
\item[(i)] If the search reads a ring of a level $m>m_0$, then $H_{m-1}<\phi$. The search reads rings on at most $\log^+(b/H_{m_0})+2$ levels and makes at most $5^D$ lookups on each.
\item[(ii)] A cell or a pair is entered at most once from each level of rings, and from at most 4 levels of rings in all.
\end{enumerate}
\end{lemmaS}
\begin{proof}
For (i), the search reaches level $m$ only after it has read ring 2 of level $m-1$, hence only if the test before that ring failed, so $H_{m-1}<\gamma\le b$ at that moment. Suppose that $s_A\le H_{m-1}$, and let the points $x$ of the origin and $y$ outside its component be at distance $s_A$. Because $A\subset a_{m-1}$, the point $y$ lies in ring 0 or 1 of $a_{m-1}$. This block has been read when the test is made. Ring 1 of level $m-1$ has been read, and ring 0 of level $m-1$ is $a_{m-1}$, which is contained in the rings 0 and 1 of $a_{m-2}$, read earlier, or is $a_{m_0}$ itself when $m-1=m_0$. If $s_A<b$, (P1) gives $\gamma\le s_A\le H_{m-1}$, a contradiction. If $s_A\ge b$, then $s_A>H_{m-1}$, because $H_{m-1}<b$. In both cases $H_{m-1}<\phi$. For the count, the last level $m$ that is read satisfies $H_{m-1}<b$ when $m>m_0$, and the rings 0 to 2 of a cell have at most $5^D$ cells.

For (ii), the cells read in the rings of one level are distinct, and the path of the descent from a cell of a ring to a given cell or pair is unique, which gives the first claim. Let $v$ be a cell entered from a ring of level $m$, or the second cell of a pair entered from such a ring. Its ancestor of level $m$ lies in the rings 0 to 2 of $a_m$, so every point of $v$ is within $3\sqrt D\,H_m$ of every point of the origin. By (P2), $v$ contains an alien of the origin, at distance at least $s_A\ge\phi$ from every point of the origin. Hence $3\sqrt D\,H_m\ge\phi$. If $m>m_0$, part (i) gives $H_{m-1}<\phi$, that is, $H_m<2\phi$. Every such $m>m_0$ therefore has $H_m$ in the interval $[\phi/(3\sqrt D),2\phi)$, which contains $H_m$ for at most $\lfloor\log_2(6\sqrt D)\rfloor+1=4$ values of $m$ when $D\le3$. If $m_0$ is also such a level and $H_{m_0}\ge\phi$, no higher level is read, by part (i), and the count is one. Otherwise $H_{m_0}<\phi$, and $m_0$ is one of the at most 4 values.
\end{proof}

\begin{lemmaS}[cost of one search]\label{lem:search}
For a node origin $A$, let $z_A$ be the number of stored cells contained in $A$, the cell $A$ included, and for a point origin let $z_A=0$. For every set of points, the search costs at most
\[
c_D\Bigl[1+\log^+(b/h)+(1+|A|)\bigl(1+(b/h)^D\bigr)+z_A+\sum_{i\in A}N_i(b+2\sqrt D\,h)\Bigr]
\]
operations, where the sum is over the points of the origin, a single point for a point origin. On the good event, for $n\ge n_0$, a search under a search bound $b\le2\varepsilon_n$ costs at most $c_5|A|\log n$ operations.
\end{lemmaS}
\begin{proof}
Lemma~\ref{lem:levels}(i) bounds the lookups. \emph{Point origin.} The cells entered from the rings of level $m$ are stored descendants, on the levels 0 to $m$, of at most $5^D$ cells of level $m$, so they number at most $5^D\sum_{m'\le m}2^{D(m-m')}\le2\cdot5^D2^{Dm}$. Summing over the levels read, up to the last one $m_1$, gives at most $4\cdot5^D2^{Dm_1}$ entries. If $m_1\ge1$, then $H_{m_1-1}<b$ by Lemma~\ref{lem:levels}(i), that is, $2^{m_1}<2b/h$, so there are at most $4\cdot5^D(1+(2b/h)^D)$ entries. The entry of a cell above level 0 costs $O(4^D)$ operations, for the tests on its children and their ordering. The entry of a fine cell costs a constant plus its number of points, because the scan reads every point of the cell. A fine cell that is entered has a lower bound of less than $\gamma\le b$, so all its points are within $b+\sqrt D\,h$ of $i$. Distinct fine cells are disjoint, and each is entered at most 4 times by Lemma~\ref{lem:levels}(ii), so the scans read at most $4N_i(b+\sqrt D\,h)\le4N_i(b+2\sqrt D\,h)$ points.

\emph{Node origin.} The descent enters pairs of two types. A pair of the first type is $(A,v)$ with $v$ of a level between $m_0$ and the level of the ring. As for a point origin, at most $2\cdot5^D2^{D(m-m_0)}$ such pairs are entered from the rings of level $m$, and at most $4\cdot5^D(1+(2b/H_{m_0})^D)$ in all. A pair of the second type is $(u,v)$ with $u$ a stored cell of level $m'\le m_0$ inside $A$, the cell $A$ included, and $v$ of level $m'$ or $m'-1$. The cell $v$ is at a distance of less than $b$ from $u$, because an entered pair has a lower bound of less than $\gamma\le b$ (Section~S2). For a fixed $u$ there are at most $2(4b/H_{m'}+4)^D$ such cells $v$. Let $z_{m'}$ be the number of stored cells of level $m'$ inside $A$, so that $\sum_{m'}z_{m'}=z_A$ and $z_{m'}\le|A|$. With $(x+y)^D\le2^{D-1}(x^D+y^D)$, the number of pairs of the second type is at most
\[
\sum_{m'}z_{m'}\,2(4b/H_{m'}+4)^D\le2^D\Bigl[4^Dz_A+(4b/h)^D\sum_{m'}z_{m'}2^{-Dm'}\Bigr]\le8^D\bigl[z_A+2|A|(b/h)^D\bigr].
\]
By Lemma~\ref{lem:levels}(ii) each such pair is entered from at most 4 levels of rings, and each entry costs $O(4^D)$ operations. For a pair of fine cells $(u,v)$ the cost is at most $|u|(1+|v|)$, where $|u|$ is the number of points of $u$. The sum of $|u|$ over these entries is at most $4\sum_u|u|(2b/h+3)^D\le c_D|A|((b/h)^D+1)$, with the sum over the fine cells $u$ inside $A$. For each point $i$ of $u$ the cells $v$ lie within $b+2\sqrt D\,h$ of $i$, and each pair of fine cells is entered at most 4 times, which gives the last term.

\emph{Short search bounds.} Let $b\le2\varepsilon_n$ on the good event. By (C3), $(b/h)^D\le(2c_0/c_1)^D\log n$ and $\log^+(b/h)=O(\log\log n)$. Because $b+2\sqrt D\,h\le4\varepsilon_n$, (G2) gives $N_i(b+2\sqrt D\,h)\le c_3\log n$. A node has $z_A\le|A|(m_0+1)\le|A|\Lambda=O(|A|\log n)$.
\end{proof}

\begin{lemmaS}[work outside the searches]\label{lem:outside}
On the good event, for $n\ge n_0$, the number of stored cells of all levels is at most $c_6n$. A round costs $O(n(K+\log n))$ operations outside the searches, plus $O(n)$ for each pass of phase B. In one pass, no node origin contains another, and the sum of $z_A$ over the node origins is at most $c_6n$.
\end{lemmaS}
\begin{proof}
The number of stored cells of level $m$ is at most $n$ and at most $(M/2^m+1)^D$, where $M\le2\Delta/h+1$ is the largest number of fine cells along an axis. The sum over $m$ is at most $2^{D-1}(2M^D+\Lambda)=O(n)$ by the lower bound of (G0) and the bound on $\Lambda$ of (C3). Marking the uniform cells, counting the saturated points and computing the smallest radii of the nodes are linear in the number of stored cells and points. Phase A reads at most $K$ entries of the list of each point that is not saturated. The round makes $O(n)$ operations on the structure that maintains the components, each of which costs $O(\log n)$, and phase C is linear in the number of components. Its parallel form is linear as well, because the code abandons a walk along the selected edges after a constant number of steps and then runs the sequential form (Section~D6). The same holds for the nearest-neighbor round. Merging the candidates of the threads is linear in the number of components, because the number of threads is constant. A pass of phase B examines each node that it treats in constant time, apart from its search and from the radii that the search raises, which number at most $n$ in a pass. It examines each fine cell in time proportional to its number of points. A pass therefore costs $O(n)$ besides its searches, and the choice of the points and nodes of the next pass is also $O(n)$. The procedure \textsc{Treat} does not descend below a node that it treats as a whole, and a later pass treats a subset of the points and nodes of the pass before, so the nodes treated in a pass are disjoint and the stored cells inside them are distinct.
\end{proof}

\begin{lemmaS}[searches of one round]\label{lem:round}
On the good event, for $n\ge n_0$, every round has the following properties.
\begin{enumerate}
\item[(i)] The searches from the points and nodes of the components that are not closed cost $O(n\log n)$ operations.
\item[(ii)] Let $C$ be a closed component, $m_C$ the weight of the lightest edge leaving it, and $k^*$ the first pass with $t_{k^*}>m_C$. Then $t_{k^*}\le\max(h,2m_C)\le3\varepsilon_n/2$, and $C$ is not pending after pass $k^*$ or after any later pass.
\item[(iii)] Every pass $k$ of the round has $t_k\le3\varepsilon_n/2<\tau$, so no search uses the priority queue of Section~S2. The round has $O(\log\log n)$ passes, and the searches from the points and nodes of the closed components cost $O(n\log n)$ operations.
\end{enumerate}
\end{lemmaS}
\begin{proof}
\emph{Part (i).} A candidate that phase A leaves is the distance from some point $j$ to an entry of its list, hence at most $r_j\le \varepsilon_n$ by (C1). This holds also when the edge was offered by a point of another component. By (P3) the search bound of an origin of a component $C$ that is not closed is therefore at most $\varepsilon_n$. Each such origin searches at most once in the round. In pass 0 it is treated once. A node of a component that is not closed is not treated again. A point of such a component can be treated again, in a leaf that also holds a point of a pending component. It was then discarded, and is discarded again because the candidate does not increase, or it has a kept alien and offers it in constant time, or it searched and found nothing, and its radius was raised to the search bound, which is at least the current candidate. The priority queue serves closed components only, so Lemma~\ref{lem:search} applies, and an origin costs at most $c_5|A|\log n$. The origins of a round are disjoint sets of points.

\emph{Part (ii).} By (C2) with $U=C$, $m_C\le3\varepsilon_n/4$. If $k^*=0$, then $t_0=h\le \varepsilon_n$ by (C3). If $k^*\ge1$, then $t_{k^*-1}\le m_C$, so $t_{k^*}\le2m_C$. Step 2 of the proof of Proposition~\ref{prop:hyp} shows that $C$ is not pending after pass $k^*$ if $k^*=0$ or $C$ is pending after pass $k^*-1$, that $C$ was not pending after an earlier pass otherwise, and that a component that is not pending stays so.

\emph{Part (iii).} A pass $k+1$ takes place only if some closed component $C$ is pending after pass $k$, and then $k+1\le k^*(C)$ by part (ii). Every pass $k$ of the round therefore has $t_k\le3\varepsilon_n/2$. By (C3) this is at most $(3c_0/(2c_1))(\log n)^{1/D}h$, which is less than $\tau=h(\log_2n)^{3/4}$ for $n\ge n_0$, because $1/D<3/4$. No search of the round therefore uses the priority queue, and Lemma~\ref{lem:search} applies to every search. With $J$ the number of passes, $2^{J-1}h=t_{J-1}\le3\varepsilon_n/2$, so $J\le\log_2(3\varepsilon_n/h)=O(\log\log n)$ by (C3). Let $q_k=t_k+2\sqrt D\,h$. For $n\ge n_0$, $2\sqrt D\,h\le0.3\,\varepsilon_n$, because $\varepsilon_n/h\ge(c_0/c_2)(\log n)^{1/D}$ by (G0), so $q_k\le1.8\,\varepsilon_n\le x_{\max}$ for $D\le3$, and (G3) applies to every $q_k$. In pass $k$ an origin of a closed component makes at most one search, under a search bound of at most $t_k$. By Lemma~\ref{lem:search}, with $(b/h)^D\le2^{Dk}$ and $\log^+(b/h)\le k$, the search costs at most
\[
c_D\Bigl[1+k+(1+|A|)(1+2^{Dk})+z_A+\sum_{i\in A}N_i(q_k)\Bigr].
\]
The origins of one pass are disjoint sets of points, at most $n$ of them, and the sum of $z_A$ is at most $c_6n$ by Lemma~\ref{lem:outside}. Summing over the origins of pass $k$ and using (G3),
\[
\text{cost of pass }k\le c_D\bigl[n(1+k)+2n(1+2^{Dk})+c_6n+c_4n(1+nq_k^D)\bigr].
\]
Because $q_k\le(1+2\sqrt D)2^kh$ and $nh^D\le c_2^D$, we have $nq_k^D\le c\,2^{Dk}$. Summing over $k=0,\dots,J-1$ gives $\sum_kn(1+k)\le nJ^2=O(n(\log\log n)^2)$ and $\sum_k2^{Dk}\le2\cdot2^{D(J-1)}\le2(2\varepsilon_n/h)^D=O(\log n)$. The total is $O(n\log n)$.
\end{proof}

\begin{lemmaS}[index and lists]\label{lem:build}
On the good event, for $n\ge n_0$, the index and the lists cost $O(n\log n)$ operations.
\end{lemmaS}
\begin{proof}
The choice of the side makes at most 17 trials, each of which computes the cells of the points, sorts them and counts the occupied cells. The index is then built by a constant number of sorts of the cell codes and of linear scans, at a cost of $O(n\log n)$. For the lists, each fine cell makes $5^D$ lookups, and each point computes distances only to the points of the rings 0 to 2 of its cell, which are all within $3\sqrt D\,h\le4\varepsilon_n$ of it and number $O(\log n)$ by (G2). If the test of completeness of Section~\ref{sec:grid} fails after ring 2, the list continues on ring 3 and on coarser levels. While it holds fewer than $K$ points, it reads without omission. By (G1), the list holds $K$ points once the block read contains $B(X_i,\varepsilon_n/4)$, and every point within $3H_m$ of $X_i$ lies in the block of rings 0 to 3 of the cell of level $m$ that contains $X_i$. This reading therefore stops on a level $m'$ with $m'=0$ or $3H_{m'-1}<\varepsilon_n/4$. In the first case $H_{m'}=h<\varepsilon_n/4$ for $n\ge n_0$, by the upper bound of (G0), and in the second $H_{m'}=2H_{m'-1}<\varepsilon_n/6$. All points read therefore lie within $4\sqrt D\,H_{m'}<4\varepsilon_n$ of $X_i$. Afterwards the list omits by its $K$th distance and stops within a constant number of levels. The descent visits the stored descendants of each cell of a ring. On level $m$ it visits at most $2\cdot7^D2^{Dm}=O((H_m/h)^D)$ cells, a number that is geometric in $m$, so the whole descent visits $O((\varepsilon_n/h)^D)=O(\log n)$ cells, and the points that it scans lie within $4\varepsilon_n$ of $X_i$. The continuation does not scan again a fine cell of the block already read, so it scans each point at most once. The continuation therefore costs $O(\log n)$ operations for each point.
\end{proof}

\paragraph{Proof of Theorem~\ref{thm:cost}.} Let $n\ge n_0$, on the good event. The nearest-neighbor round costs $O(n\log n)$, because each point reads one entry of its list and the edges are added with $O(n)$ operations on the structure that maintains the components, each of which costs $O(\log n)$. After it there are at most $\lceil\log_2n\rceil$ rounds (Section~\ref{sec:alg}). In a round, Lemma~\ref{lem:outside} gives $O(n(K+\log n))$ operations plus $O(n)$ for each of the $O(\log\log n)$ passes, and Lemma~\ref{lem:round} gives $O(n\log n)$ for the searches. Lemma~\ref{lem:build} covers the index and the lists. The total is at most $c\,n\log^2n$, and the good event fails with probability at most $3n^{-2}$ by Lemma~\ref{lem:good}. \qed

\end{document}

%% file: numbers.tex
\newcommand{\numBestSerialLowMax}{1.59}
\newcommand{\numBestSerialLowMin}{1.22}

\newcommand{\numBestSerialTenMin}{2.07}

\newcommand{\numBestTwelveLowMax}{3.22}
\newcommand{\numBestTwelveLowMin}{2.03}

\newcommand{\numBestTwentyLowMax}{3.10}
\newcommand{\numBestTwentyLowMin}{1.94}

%% file: numbers_exact.tex
\newcommand{\numExactCobraLarge}{96}
\newcommand{\numExactCobraSmall}{58}

%% file: numbers_main.tex
\newcommand{\numBestMin}{1.22}
\newcommand{\numBestLowMax}{3.22}
\newcommand{\numBestTenMin}{1.95}
\newcommand{\numBestTenMax}{9.37}
\newcommand{\numWorstMarginPct}{16.2}
\newcommand{\numMedBestTenMin}{1.91}
\newcommand{\numLeafSerialMin}{1.81}

\newcommand{\numBothMin}{1.80}

\newcommand{\numQfmFixedTwelveMin}{26}
\newcommand{\numQfmFixedTwelveMax}{33}

\newcommand{\numGainCobraMin}{4.4}
\newcommand{\numGainCobraMax}{5.6}
\newcommand{\numGainPargeoMin}{3.4}
\newcommand{\numGainPargeoMax}{5.4}
\newcommand{\numGainQfmMin}{2.0}
\newcommand{\numGainQfmMax}{2.7}
\newcommand{\numDenseTenMin}{1.95}
\newcommand{\numDenseTenMax}{2.56}
\newcommand{\numGapTenMin}{7.84}
\newcommand{\numGapTenMax}{9.37}
\newcommand{\numTenChangeMaxPct}{18}

\newcommand{\numEachPargeoTenMin}{22}
\newcommand{\numEachPargeoTenMax}{74}
\newcommand{\numEachMlpackLowMin}{4.3}
\newcommand{\numEachMlpackLowMax}{6.6}
\newcommand{\numEachMlpackTenMin}{16}
\newcommand{\numEachMlpackTenMax}{27}

\newcommand{\numDenseListsPct}{88}

\newcommand{\numQfmLaterLowMin}{2.3}
\newcommand{\numQfmLaterLowMax}{4.3}
\newcommand{\numQfmLaterTenMin}{14}
\newcommand{\numQfmLaterTenMax}{56}
\newcommand{\numListsFirstLowMin}{2.2}
\newcommand{\numListsFirstLowMax}{3.0}
\newcommand{\numListsFirstTenMin}{0.6}
\newcommand{\numListsFirstTenMax}{1.5}

%% file: numbers_other.tex
\newcommand{\numMemOverMin}{1.5}
\newcommand{\numMemOverMax}{2.5}
\newcommand{\numMemOverTwentyMin}{1.9}
\newcommand{\numMemOverTwentyMax}{3.1}

\newcommand{\numMemPargeoLowMin}{2.5}
\newcommand{\numMemPargeoLowMax}{4.3}
\newcommand{\numMemPargeoTenMin}{0.6}
\newcommand{\numMemPargeoTenMax}{6.0}
\newcommand{\numMemCobraTenMin}{38}
\newcommand{\numMemCobraTenMax}{60}

%% file: numbers_phases.tex
\newcommand{\numNoSearchMin}{72}
\newcommand{\numListsLowMin}{45}
\newcommand{\numListsLowMax}{64}
\newcommand{\numListsTenMin}{67}
\newcommand{\numListsTenMax}{89}

\newcommand{\numNNMin}{68.7}
\newcommand{\numNNMax}{81.2}
\newcommand{\numListFirstMin}{97.6}
\newcommand{\numListSecondMin}{62}
\newcommand{\numListSecondMax}{96}

\newcommand{\numPointSearchMax}{27.7}
\newcommand{\numNodeSearchMax}{8.4}
\newcommand{\numClimbPointMax}{0.06}
\newcommand{\numClimbNodeMax}{0.19}
\newcommand{\numRingsMin}{2.0}
\newcommand{\numRingsMax}{2.4}
\newcommand{\numMemoTotal}{101}

\newcommand{\numSearchTotal}{937,239}

%% file: numbers_ablation.tex
\newcommand{\numAblNodeOne}{34.7}
\newcommand{\numAblNodeSix}{27.1}

\newcommand{\numAblTreeOneMin}{14}
\newcommand{\numAblTreeOneMax}{54}

\newcommand{\numAblRepeatGrid}{1.3}
\newcommand{\numAblRepeatKd}{2.8}

%% file: numbers_parts.tex
\newcommand{\numNoVecLowOneMin}{1.03}
\newcommand{\numNoVecLowOneMax}{1.28}
\newcommand{\numNoVecLowTwentyMin}{2.20}
\newcommand{\numNoVecLowTwentyMax}{3.14}
\newcommand{\numNoVecTenOneMin}{1.55}
\newcommand{\numNoVecTenOneMax}{4.09}
\newcommand{\numVecGridOneMin}{13}
\newcommand{\numVecGridOneMax}{29}
\newcommand{\numVecGridTwentyMed}{7}

\newcommand{\numVecWithLowOneMin}{1.22}
\newcommand{\numVecWithLowOneMax}{1.59}
\newcommand{\numVecWithLowTwentyMin}{2.25}
\newcommand{\numVecWithLowTwentyMax}{3.10}
\newcommand{\numVecWithTenOneMin}{2.07}
\newcommand{\numVecWithTenOneMax}{8.51}
\newcommand{\numNoVecMedDelaunayPct}{1}

\newcommand{\numSepGapTen}{29}
\newcommand{\numSepGapThirty}{42}
\newcommand{\numSampleOneMin}{5}
\newcommand{\numSampleOneMax}{8}
\newcommand{\numPassTwentyMaxPct}{5.7}

\newcommand{\numSideTwentyPct}{7.6}
\newcommand{\numQueueMedMin}{0.1}
\newcommand{\numQueueMedMax}{1.3}
\newcommand{\numQueueMaxPct}{4.6}

%% file: table_data.tex
\begin{table}[t]\centering\small
\caption{Data sets.}
\label{tab:data}
\begin{tabular}{lrrl}\toprule
Set & $n$ & $D$ & Type \\ \midrule
LiDAR 2D & 1,000,000 & 2 & terrain, projected \\
Antarctica & 553,475 & 2 & ice-velocity mesh \\
Uniform 2D & 1,000,000 & 2 & uniform in $[0,1]^2$ \\
GM-2 (gap 3) & 200,000 & 2 & 50 Gaussian clusters \\
GM-2 (gap 10) & 200,000 & 2 & 50 Gaussian clusters \\
GM-2 (gap 30) & 200,000 & 2 & 50 Gaussian clusters \\
Dragon & 435,545 & 3 & scanned surface \\
Armadillo & 172,974 & 3 & scanned surface \\
Carburetor & 251,320 & 3 & CAD surface \\
Honolulu & 202,740 & 3 & terrain mesh \\
Topo & 413,250 & 3 & terrain mesh \\
LiDAR 3D & 1,000,000 & 3 & terrain \\
Uniform 10D & 100,000 & 10 & uniform in $[0,1]^{10}$ \\
GM-10 (gap 3) & 100,000 & 10 & 50 Gaussian clusters \\
GM-10 (gap 10) & 100,000 & 10 & 50 Gaussian clusters \\
GM-10 (gap 30) & 100,000 & 10 & 50 Gaussian clusters \\
\bottomrule\end{tabular}\end{table}

%% file: table_main_only.tex
\begin{table}[t]\centering\small
\caption{Wall-clock seconds on one core and with 12 threads. The column \qfm{} gives the fastest of its three variants, without its final sort. The column best gives the fastest other code (qfm stands for \qfm{}) and its time, and the column $\times$ gives that time divided by the time of COBRA.}
\label{tab:main}
\setlength{\tabcolsep}{2pt}
\begin{tabular}{l rr lrr rr lrr}\toprule
 & \multicolumn{5}{c}{one core} & \multicolumn{5}{c}{12 threads} \\ \cmidrule(lr){2-6}\cmidrule(lr){7-11}
Set & COBRA & \qfm{} & \multicolumn{2}{c}{best} & $\times$ & COBRA & \qfm{} & \multicolumn{2}{c}{best} & $\times$ \\ \midrule
LiDAR 2D & 0.434 & 0.678 & qfm & 0.678 & 1.56 & 0.083 & 0.333 & ParGeo & 0.223 & 2.67 \\
Antarctica & 0.317 & 0.385 & qfm & 0.385 & 1.22 & 0.058 & 0.182 & qfm & 0.182 & 3.15 \\
Uniform 2D & 0.523 & 0.830 & qfm & 0.830 & 1.59 & 0.097 & 0.370 & ParGeo & 0.313 & 3.22 \\
GM-2 (gap 3) & 0.114 & 0.156 & Delaunay & 0.147 & 1.29 & 0.025 & 0.069 & ParGeo & 0.064 & 2.62 \\
GM-2 (gap 10) & 0.114 & 0.153 & Delaunay & 0.147 & 1.28 & 0.025 & 0.069 & ParGeo & 0.066 & 2.66 \\
GM-2 (gap 30) & 0.119 & 0.155 & Delaunay & 0.147 & 1.24 & 0.027 & 0.069 & ParGeo & 0.065 & 2.37 \\
Dragon & 0.291 & 0.398 & qfm & 0.398 & 1.37 & 0.054 & 0.161 & ParGeo & 0.152 & 2.82 \\
Armadillo & 0.104 & 0.144 & qfm & 0.144 & 1.39 & 0.021 & 0.061 & ParGeo & 0.052 & 2.52 \\
Carburetor & 0.190 & 0.261 & qfm & 0.261 & 1.37 & 0.034 & 0.097 & qfm & 0.097 & 2.86 \\
Honolulu & 0.093 & 0.119 & qfm & 0.119 & 1.28 & 0.019 & 0.060 & ParGeo & 0.047 & 2.48 \\
Topo & 0.204 & 0.323 & qfm & 0.323 & 1.58 & 0.041 & 0.148 & ParGeo & 0.083 & 2.03 \\
LiDAR 3D & 0.739 & 0.999 & qfm & 0.999 & 1.35 & 0.146 & 0.407 & ParGeo & 0.336 & 2.29 \\
Uniform 10D & 1.908 & 3.940 & qfm & 3.940 & 2.07 & 0.325 & 0.633 & qfm & 0.633 & 1.95 \\
GM-10 (gap 3) & 1.859 & 4.059 & qfm & 4.059 & 2.18 & 0.312 & 0.725 & qfm & 0.725 & 2.33 \\
GM-10 (gap 10) & 0.363 & 3.089 & qfm & 3.089 & 8.51 & 0.085 & 0.718 & qfm & 0.718 & 8.44 \\
GM-10 (gap 30) & 0.316 & 2.627 & qfm & 2.627 & 8.32 & 0.068 & 0.633 & qfm & 0.633 & 9.34 \\
\bottomrule\end{tabular}\end{table}